\pdfoutput=1
\documentclass[manuscript,nonacm]{acmart}
\AtBeginDocument{%
  \providecommand\BibTeX{{%
    \normalfont B\kern-0.5em{\scshape i\kern-0.25em b}\kern-0.8em\TeX}}}
\usepackage{xcolor}
\usepackage{wrapfig}
\definecolor{baseline}{HTML}{FF8888}
\definecolor{ueq}{HTML}{ABE2AB}
\definecolor{ueeqp}{HTML}{AE80FF}

\usepackage{booktabs}
\usepackage{colortbl}
\usepackage{rotating} 

\newcommand\citetodo[1]{\textcolor{olive}{[CITE]}}

\newcommand\selfref[2]{#2}

\setcopyright{acmlicensed}
\copyrightyear{2027}
\acmYear{2027}
\acmConference[CHI '27]{ACM CHI Conference on Human Factors in Computing Systems}{May 10--14,
2027}{Pittsburgh, PA, USA}
\acmDOI{}
\acmISBN{}

\usepackage{tabularx} 
\usepackage{changepage}
\usepackage{adjustbox}
\usepackage{subcaption}
\usepackage{multirow}
\usepackage{placeins} 

\begin{document}

	\title[Persuading Metrics]{Persuading Metrics: How User Evaluation Data Shapes Professional Designers' Willingness to Reject Dark Patterns}

\author{Hauke Sandhaus}
\orcid{0000-0002-4169-0197}
\email{hgs52@cornell.edu}
\affiliation{%
  \institution{Digital Life Initiative, Cornell Tech}
  \streetaddress{2 W Loop Rd}
  \city{New York}
  \state{NY}
  \postcode{10044}
  \country{USA}}

\author{Doris Maria Rhomberg}
\orcid{0009-0003-7542-3438}
\email{doris.rhomberg@live.de}
\affiliation{%
  \institution{Digital Life Initiative (visiting), Cornell Tech}
  \city{New York}
  \state{NY}
  \country{USA}}

\author{Helen Nissenbaum}
\orcid{0000-0002-6485-6997}
\email{hn288@cornell.edu}
\affiliation{%
  \institution{Digital Life Initiative, Cornell Tech}
  \city{New York}
  \state{NY}
  \country{USA}}

\renewcommand{\shortauthors}{Sandhaus, Rhomberg, Nissenbaum}

\begin{abstract}
In product practice, UX evaluation tools are often treated as neutral measurement instruments, yet the metrics designers see may determine what they can recognize as ethically problematic. In a randomized three-condition experiment, 141 UX professionals evaluated social media interfaces containing dark patterns, with or without dashboards summarizing ratings from 126 users. When dashboards included persuasion-focused items alongside standard User Experience Questionnaire (UEQ) data, designers rejected manipulative interfaces at nearly double the rate of a no-data baseline (56.2\% vs.\ 30.0\%); UEQ data alone produced an intermediate shift (43.9\%). Confidence stayed high: designers without evaluation data were confidently uncalibrated. Analysis of 1,403 written justifications showed that persuasion-focused data shifted reasoning from business-focused and aesthetic reasoning toward manipulation awareness and ethics-focused reasoning. We introduce \emph{indecent persuasion}, behavioral influence users experience as pressuring, addictive, covert, or deceptive, as a dimension of user experience standard instruments fail to capture.

\end{abstract}



\begin{teaserfigure}
    \centering
    \includegraphics[width=0.95\linewidth]{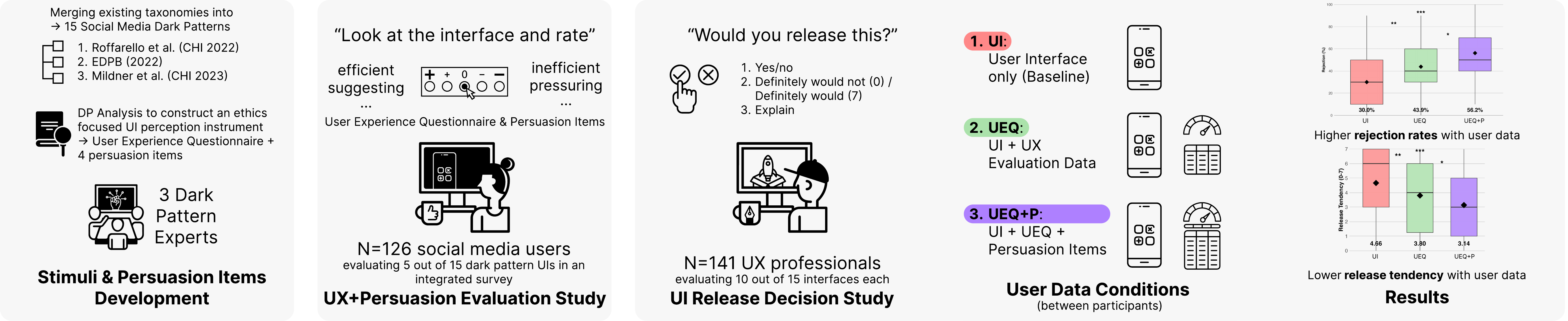}
\caption{Multi-stage study design and results showing stepwise increase in UX designers' rejection of dark patterns when provided with persuasion-focused evaluation data (UEQ+P) alongside standard UX metrics. Mixed effects analysis reveals large condition effects ($\chi^2$(2) = 32.65, \textit{p} < 0.001) with substantial practical differences in design decisions.}
    \label{fig:use-case-examples}
    \Description{Five-panel overview of the study, left to right. Panel 1, Stimuli and Persuasion Items Development: existing taxonomies (Roffarello et al. CHI 2022, EDPB 2022, Mildner et al. CHI 2023) merged into 15 social media dark patterns, and a dark-pattern analysis informing an ethics-focused UI perception configuration, the User Experience Questionnaire plus four persuasion items, with input from three dark pattern experts. Panel 2, UX+Persuasion Evaluation Study: 126 social media users each rated 5 of 15 dark pattern interfaces in an integrated survey using UEQ and persuasion semantic differentials (e.g., efficient/inefficient, suggesting/pressuring). Panel 3, UI Release Decision Study: 141 UX professionals each evaluated 10 of 15 interfaces, deciding release yes/no, rating release tendency (0 = definitely would not to 7 = definitely would), and explaining each decision. Panel 4, User Data Conditions (between participants): UI, user interface only (baseline); UEQ, UI plus UX evaluation data; UEQ+P, UI plus UEQ plus persuasion items. Panel 5, Results: box plots showing higher rejection rates with user data (30.0\%, 43.9\%, 56.2\%) and lower release tendency (raw means 4.66, 3.80, 3.14).}
\end{teaserfigure}

\maketitle

\section{Introduction}

Designers do not evaluate interfaces in a vacuum. They work within metric-driven workflows~\cite{Rodden2010-fw, Patel2024-se} that promise companies objective decision-making at scale~\cite{Vermeeren2010-hf, Schrepp2017-xg}. These instruments determine which signals reach designers, and, consequently, which design outcomes they can recognize as problematic.

Yet standard questionnaires such as the User Experience Questionnaire (UEQ)~\cite{laugwitz_construction_2008} and System Usability Scale (SUS)~\cite{brooke_sus_1995}, on which companies rely heavily for end-user product experience~\cite{Hinderks2019-cb}, focus on usability and hedonic quality, not on whether designs pressure, deceive, or manipulate. Dark patterns, interface strategies designed to manipulate user behavior at the expense of autonomy, privacy, and wellbeing~\cite{gray_dark_2018, Luguri2021-qv}, can score comparably to non-manipulative alternatives on these instruments~\cite{calawen_dark_2022}. Designers themselves report a strong sense of ethical responsibility toward users, yet routinely face ethical tensions they must negotiate indirectly, lacking structured support for determining when a design crosses ethical lines~\cite{Sanchez-Chamorro2023-de, Wong2021-dq, Lev-Ari2024-eh}. As long as evaluation tools do not make ethical dimensions explicit, these tensions remain background concerns rather than decision-relevant signals.

We argue that the gap between what evaluation tools surface and what designers care about is a structural constraint on professional ethical judgment. Conversely, evaluation tools can serve as ethical levers by making underlying ethical qualities legible during routine product testing, giving designers who are already concerned about a design data to argue with.

Throughout this paper, we use the term \emph{indecent persuasion} for behavioral influence that is not autonomy-preserving: influence that pressures users, fosters compulsive engagement, hides its workings, or deceives, rather than appealing to users' conscious and reasoned choice~\cite{Noggle2022-od, Susser2019-zs}. The term situates the construct on the continuum that philosophers and legal scholars draw from acceptable, transparent persuasion through manipulation to outright coercion~\cite{Susser2019-zs, Noggle2022-od}: indecent persuasion covers the middle region that dark patterns and deceptive design research documents empirically~\cite{gray_dark_2018}. Where dark pattern taxonomies classify what designers build~\cite{gray_dark_2018, mildner_about_2023}, indecent persuasion names what users feel: a dimension affected people can report on, but standard instruments do not ask about. Dark patterns, in other words, are the concrete interface techniques; indecent persuasion is the user-experienced quality that makes many of them feel wrong. Users have many words for this experience (pressured, tricked, hooked); we use this term because a questionnaire dimension needs a name that covers them and marks the contrast with acceptable persuasion. The four persuasion items introduced below (\textit{pressuring}, \textit{addictive}, \textit{covert}, \textit{deceptive}) operationalize facets of this construct. Such distinctions are typically invisible in standard UX metrics, although we believe they are a crucial part of user experience.

Our work demonstrates that \emph{metrics make ethical values salient} and that ethically focused metrics can \emph{trigger ethical sensibility} in design decision-making.

A premise of our study design deserves stating up front: we treat rejecting a dark pattern interface as the ethically preferable decision in our study context. Work on reflective design argues that slowing down or interrupting habitual design action can help designers notice value tensions and question whether a particular solution should ship at all~\cite{Sengers2005-rf}. Research on professional responsibility shows that designers are expected to serve user interests~\cite{Sanchez-Chamorro2023-de}\footnote{Sanchez-Chamorro and colleagues advocate the term ``manipulative design'' over ``dark patterns''. Although we acknowledge the case for this alternative, we retain ``dark patterns'' for continuity with the regulatory and HCI literature our stimuli derive from, and use ``deceptive design'' where sources do.}. Consolidated taxonomies, in turn, characterize our stimuli, social media dark patterns, as normatively problematic~\cite{gray_dark_2018}.

To test whether the evaluation data designers see changes their release decisions, we ran one experiment with professional designers. The evaluation data shown in that experiment was not simulated: it comes from an initial End-User Evaluation Study with social media users~\cite{Rhomberg2024-qe, Sandhaus2026-ug}. For that study, the UEQ was augmented with four supplementary semantic differential items designed to capture user reactions to behavioral influence. We refer to this augmented configuration as UEQ+P, following the modular extension logic of the UEQ+ framework; the `P' denotes persuasion, reflecting our focus on ethical concerns that are directly experienceable by end users. These items allow participants to rank design influence on a continuum (e.g., \textit{pressuring} vs. \textit{suggesting}, \textit{covert} vs. \textit{revealed}) to help distinguish indecent forms of persuasion from those that are ethically acceptable. The stimuli follow a consolidated taxonomy of social media dark patterns, derived from academic literature and regulatory guidelines, and show interfaces that are widely recognized as unethical but commonly used in practice. In the End-User Evaluation Study, 126 social media users rated these interfaces on the standard UEQ items and the persuasion items. This evaluation data was then shown to 141 UX professionals in our main experiment. When these designers were provided with UEQ+P evaluation data alongside standard UX metrics, they rejected interfaces containing dark patterns at nearly double the rate (56.2\% vs. 30.0\%); without any user testing results, acceptance rates for these manipulative designs remained substantially higher. Together, these results show that indecent persuasion, an ethically problematic practice, can be captured with UX-style metrics, and that such metrics substantially influence professionals' ethical judgments.

This finding has important implications, particularly as metrics become increasingly central to design practice. With the rise of automated A/B testing, computational design tools, and AI-driven interface generation, evaluation metrics will likely become even more influential in shaping design outcomes~\cite{Thomas2022-tg}. Incorporating ethical dimensions into these metrics can guide designers, including those without ethics training, as well as AI-assisted and fully automated design pipelines, toward more ethical decisions by making ethical considerations salient during evaluation.

The paper makes three key contributions: (1) empirical evidence that evaluation metrics actively shape ethical design decisions rather than merely measuring them, (2) demonstration that persuasion-focused evaluation data (UEQ+P) makes indecent persuasion visible during routine evaluation and shifts release decisions accordingly, and (3) evidence that designers not relying on user testing may be overconfident in their decision-making and moral justifications.

In the subsequent sections, we first review existing UX metrics and examine how dark patterns are assessed in the literature. We then describe our method: the creation of the stimuli and persuasion items, the end-user ratings that serve as evaluation data, and the experiment that tests how this data shapes professional design decisions. Finally, we present our findings and discuss the broader vision for establishing ethics-focused user metrics as a direction for future work.

\section{Literature Review}

Designers have decades of values-in-design work and ethics tools to draw on, yet everyday practice is still constrained by metrics and organizational pressures. We review how ethics-focused design work relates to everyday evaluation, how UX metrics are used in practice, why dark patterns are a problem for those metrics, how manipulation and autonomy are conceptualized, and what remains untested about questionnaires as ethical levers.

\subsection{Ethical Design Ideals and Practice Constraints}

Ethics-focused design frameworks position values as a central concern throughout the design process and sketch an ideal of ethically attentive design practice. Value-sensitive design~\cite{Friedman2013-mk} provides structured ways of considering human values when specifying and evaluating technology, participatory design emphasizes involving stakeholders in decisions that affect them~\cite{Sanders2002-so}, and reflective design encourages practitioners to examine the assumptions and values embedded in their work~\cite{Sengers2005-rf}. Syntheses show that values and ethics in HCI remain a wicked problem, with open questions about what counts as a value and who holds agency in design decisions~\cite{Shilton2018-xk}. Recent work on the ``turn to practice'' argues that ethics is an evolving, situated aspect of day-to-day design activity rather than adherence to abstract principles~\cite{Oz2025-eo}.

Within CHI literature, refusal and non-release are recognized as meaningful ethical actions rather than mere failures to deliver a feature. \citet{Baumer2011-rf} and \citet{Sengers2005-rf} both highlight that questioning whether a technology should exist, or whether it should be deployed in a particular form, can be an appropriate response to value tensions. \citet{Sanchez-Chamorro2023-de} further show that UX practitioners are asked to take responsibility for user autonomy and trust without being moral philosophers, and that they struggle to identify clear thresholds for when a design becomes ethically unacceptable.

Ethics-oriented tools translate frameworks such as value-sensitive and reflective design into concrete activities but mostly sit alongside everyday evaluation practices rather than inside them. Toolkits, card decks, and workshop formats such as the Ethical Design Toolkit and design ethics games foreground ethical reflection by giving teams prompts and scenarios to discuss~\cite{Gray2020-ct, D-Urquhart2021-ck, Mehta2024-pg}, and values in games research illustrates how design artifacts can embody values in systematic ways~\cite{Nissenbaum2014-rw}. Despite this long history of values in design, most of these activities remain temporally and organizationally separate from the UX testing and questionnaire-based metrics that guide everyday product decisions~\cite{Wong2021-dq, Chivukula2021-qj}. Ethics-focused methods are available and taught, but they need scaffolding before they resonate with what practitioners already do~\cite{Gray2023-dis}, so their availability does not guarantee use in industry.

Empirical studies of design work show how organizational constraints frustrate attempts to act on these ethical concerns in practice. UX professionals often employ what \citet{Wong2021-dq} calls `soft resistance' tactics, subtle strategies for advocating for ethical design choices that conflict with business goals, such as reframing project goals or making ethical concerns visible through process shifts. Other research identifies multiple dimensions of design complexity that shape ethical outcomes across individual, collaborative, and methodological levels~\cite{Chivukula2020-jt}. Accessibility research similarly highlights the difficulty of balancing business stakeholders' interests with user intentions, particularly when dark UX patterns are intentionally inserted to manipulate behavior~\cite{Karakus2023-jn}. Practitioners must therefore develop specific rhetorical strategies to argue for user-centered design decisions~\cite{Rose2016-aj}, while research on ``ethical blindness'' in organizational contexts~\cite{Palazzo2013-mj} and legal analysis of dark pattern ``disloyal design'' as wrongful self-dealing~\cite{Gunawan2025-em} suggest that responsibility for ethical outcomes is often diffused or shifted away from day-to-day design work. Part of this blindness may be instrument-induced: when evaluation tools do not include ethically relevant dimensions, they direct professionals' attention to other qualities, and a professional who notices a problem has no data with which to argue it. Our experiment tests this.

Turning values into numbers is itself a value-laden act. Value Sensitive Design expects selected values to be verified in concrete artifacts~\cite{Friedman2013-mk}, yet philosophy of technology shows that quantifying a value is never a neutral reading-off of a quantity: it requires explicit, second-order judgments about what counts as the value and shared standards for measuring it~\cite{Kroes2014-yd}. When an organization chooses what to measure, it therefore also chooses which user values matter in its decisions, and which remain invisible.

\subsection{UX Evaluation and Metrics in Practice}

UX evaluation methods aim to quantify good versus bad design in ways that can guide product decisions. According to ISO 9241-210, user experience encompasses ``a person's perceptions and responses that result from the use or anticipated use of a product, system or service'', explicitly including potential for harm~\cite{ISO9241}. The definition treats user experience as a holistic concept that aims to encompass ``all the users' emotions, beliefs, preferences, perceptions, physical and psychological responses''~\cite{ISO9241} and extends beyond immediate satisfaction to broader impacts on wellbeing and autonomy. This breadth provides little normative guidance about which aspects deserve protection from manipulation, and practitioners and academics diverge on whether UX represents a measurable quality metric or a unique experiential perspective~\cite{Lallemand2015-up}. Evaluation methods approach this experience from different angles, from expert inspection and walkthroughs to usability tests with users~\cite{jeffries1991user, Agarwal2002}.

Questionnaires translate evaluation goals into standardized numbers that can be tracked across releases. Practitioners can choose from many instruments, from the System Usability Scale (SUS)~\cite{brooke_sus_1995} to measures of workload, yet few address ethical values directly~\cite{Saad-L-Roesler-E-Phillips-B-K-Trafton-J-G2025-oe}, and reviews of measurement practice at CHI show that scale choice and adaptation are variable and often under-justified~\cite{Perrig2024-vq}. The User Experience Questionnaire (UEQ) is among the most frequently used~\cite{Diaz-Oreiro2021-bs}. It assesses 26 items across six scales: \textit{Attractiveness} (overall impression), \textit{Efficiency}, \textit{Perspicuity}, and \textit{Dependability} (pragmatic qualities), plus \textit{Stimulation} and \textit{Novelty} (hedonic qualities), each rated as a pair of adjectives from $-3$ to $+3$~\cite{laugwitz_construction_2008}. It is freely available, well documented, validated in over 30 languages, and supported by benchmarks and analysis tools~\cite{Meiners2024-or}.

In practice, UX metrics are part of broader bundles of key performance indicators (KPIs) that govern product decisions~\cite{Knight2019-gb, Schrepp2017-xg}; Spotify, for instance, combines success, guardrail, deterioration, and quality metrics in a formal decision framework for A/B tests~\cite{Schultzberg2024-zl}. Established user experience instruments such as UEQ and SUS are attractive in this landscape because they are inexpensive to administer and integrate smoothly alongside business KPIs and experimentation metrics. Practitioners in these environments still describe a strong sense of responsibility toward users, but designers and product managers negotiate it through the measurement frameworks and performance indicators their organizations prioritize~\cite{Wong2021-dq, Lev-Ari2024-eh}. Our work starts from this tension and asks how user-facing measurement can be configured so that acting on ethical concerns is part of routine evaluation.

\subsection{Dark Patterns as a Challenge for UX Metrics}
\label{sec:literature-dark-patterns-metrics}

Dark patterns crystallize the mismatch between ethical ideals and everyday metrics: business-driven designs that undermine user autonomy can still look acceptable on standard UX scores~\cite{calawen_dark_2022, Sandhaus2026-ug}. They represent interface design choices that prioritize business objectives over user interests, systematically undermining user autonomy, privacy, and wellbeing~\cite{gray_dark_2018}. These design practices are characterized by their intentional manipulation of user decision-making through exploiting psychological vulnerabilities and cognitive biases. As \citet{mathur_identifying_2020} demonstrate, dark patterns engineer users' choice architectures by either modifying the information available to users or by modifying the set of available choices, eliminating and suppressing options that disadvantage the manipulator.

Dark patterns also mark only one end of a continuum of design influence. At the other end, researchers and practitioners have proposed \textit{bright patterns}, persuasive designs that prioritize user goals and wellbeing over short-term business objectives~\cite{sandhaus_promoting_2023}, and \textit{fair patterns}, usable countermeasures matched to specific dark patterns~\cite{PotelSaville2024-fp}. Experimental work on cookie consent likewise shows that the same influence techniques can be turned toward privacy-protective choices~\cite{grasl_dark_2021}. This continuum matters for measurement: an instrument that registers perceived persuasion gradually, as the UEQ does for usability and hedonic quality, can locate a design anywhere along it, whereas classification tools only judge whether a dark pattern is present.

Direct evidence on whether conventional UX metrics register dark patterns is surprisingly thin. In one controlled comparison, \citet{calawen_dark_2022} found no significant differences in the UEQ scales Perspicuity, Efficiency, Dependability, Stimulation, and Novelty, nor in SUS scores, between manipulative and non-manipulative versions of an interface. This is a single study, but it raises the possibility that standard UX metrics, as they are typically summarized and reported, do not reliably register manipulation.

At the same time, user studies and field experiments demonstrate that manipulative design choices are both recognisable and behaviorally consequential. People can often recognize manipulative interfaces when prompted~\cite{mildner_defending_2023, Bongard-Blanchy2021-ly}, and removing manipulative features changes how people use platforms and how able they feel to engage meaningfully with content~\cite{monge_roffarello_attention_2022, Baughan2022-uh}. On social media in particular, attention-capture patterns such as infinite scrolling, autoplay, and pull-to-refresh are designed to prolong use beyond what users intend~\cite{monge_roffarello_attention_2022}. The problem, we hypothesize, is not that users cannot perceive these gradients of dark design strategies, all of which relate to what we call indecent persuasion, but that current instruments do not collect this signal; this hypothesis motivates our study.

\subsection{Autonomy, Manipulation, and Indecent Persuasion}

Designers inevitably construct choice architectures that steer users toward some actions rather than others; the ethical question is which forms of influence are acceptable, a distinction that is difficult to draw in practice~\cite{Sanchez-Chamorro2023-de}. Conceptual frameworks help. \citet{Tromp2011-iy} distinguish design influence by salience (whether the influence is apparent or hidden to the user) and force (whether it is strong or weak), which yields \textit{coercive} (strong and apparent), \textit{persuasive} (weak and apparent), \textit{seductive} (strong and hidden), and \textit{decisive} (weak and hidden) influence. \citet{Alavi2020-pd} argue that by categorizing design patterns into binary ``dark'' versus ``light'' categories, we oversimplify how users encounter these different forms of influence.

Philosophical analyses of manipulation further specify how influence can undermine autonomy even without overt coercion. Contemporary work identifies three primary forms of manipulation: \textit{bypassing reason} (influences that operate outside conscious rational deliberation), \textit{trickery} (inducing faulty mental states through deception), and \textit{pressure} (exerting non-coercive force through tactics like emotional blackmail or peer pressure)~\cite{Noggle2022-od}. Building on this foundation, \citet{Susser2019-zs} define online manipulation as ``the use of information technology to covertly influence another person's decision-making, by targeting and exploiting their decision-making vulnerabilities.'' Contemporary design research has developed frameworks for operationalizing these concepts, with \citet{Ahuja2024-vj} proposing methods for evaluating dark patterns from an autonomy perspective.

Synthesizing these accounts for our purposes, ethical harms occur when behavioral influence shifts from transparent persuasion toward what we introduced as \emph{indecent persuasion}: shaping decisions through means that are not autonomy-preserving, from influence that falls short of overt coercion to fully hidden manipulation. Manipulation can undermine autonomy by ``influencing decision-making by means that---unlike rational persuasion---do not seem to be autonomy-preserving''~\cite{Noggle2022-od}, and \citet{Susser2019-zs} distinguish manipulation from coercion and persuasion by its hidden nature, where the manipulator exploits the target's decision-making vulnerabilities covertly. Our four items correspond to these forms of influence: pressure (\textit{pressuring}), trickery (\textit{deceptive}), hidden influence (\textit{covert}), and compulsive engagement that operates outside deliberate choice (\textit{addictive}). Recent regulatory scholarship further underscores the importance of carefully distinguishing persuasive influence from deception and coercion. Yi and Li's systematic review of dark pattern regulation highlights how conceptual ambiguity about dark patterns and their harms hampers effective enforcement and calls for clearer, proactive frameworks for `diligent design'~\cite{Yi2025-pg}.

For design professionals, these philosophical and regulatory debates translate into practical questions about responsibility and intent. Persuasion itself is a legitimate and long-studied design resource; the persuasive technology tradition has likewise asked when influence ``gets dark''~\cite{themistocleous_when_2020}, and our persuasion items target exactly that boundary. Manipulation can occur even when the manipulator lacks conscious intent; people can ``behave manipulatively despite consciously intending not to''~\cite{Noggle2022-od}. This becomes particularly problematic in UX practice where, as \citet{Sanchez-Chamorro2023-de} observe, ``designers are not moral philosophers, and, although they have an intuition, we cannot always expect them to make a complete assessment of the ethical aspects of designs'' without additional support. We take from this that designers benefit from support, not that ethical judgment belongs to philosophers; whose judgment an evaluation instrument should carry is a question we return to in Section~\ref{sec:whose-ethics}. Without shared frameworks for evaluating autonomy impacts, even well-intentioned designers may inadvertently create interfaces that undermine user self-determination, particularly given evidence that dark patterns can push users toward choices that conflict with their actual preferences~\cite{Bielova2024-eb}.

\subsection{Professional Responsibility, Law, and Evaluation Instruments}

Studies of professional practice show that designers recognize ethical responsibilities but struggle to enact them within existing organizational constraints. Professionals invoke ``trust, transparency, and user autonomy'' as guiding values yet often fail to implement them under contextual pressures~\cite{Sanchez-Chamorro2023-de}, and design students show sensitivity toward user values while tacitly persuading users toward business stakeholders' goals~\cite{Chivukula2018-mv}.

Responsibility for ethical outcomes is further blurred by how organizations distribute ownership of ethics. UX professionals frequently ``rely on other roles which hold the `ethics ownership': business, managerial or legal departments''~\cite{Sanchez-Chamorro2023-de}, raising fundamental questions about responsibility attribution in design processes. This diffusion is problematic because legal scholarship characterizes dark patterns as ``disloyal design'', a form of wrongful self-dealing that takes advantage of design affordances to the detriment of vulnerable users~\cite{Gunawan2025-em}. Taken together, this work underscores that designers and product teams may be committed to user autonomy and wellbeing in principle, yet lack practical levers within existing processes and metrics to act on these commitments consistently.

Certain strong types of design influence are also regulated by law. The EU Digital Services Act prohibits online platforms from designing interfaces that deceive or manipulate users or impair their ability to make free and informed decisions~\cite{EU2022-dsa}; the EU AI Act bans AI systems that deploy manipulative or deceptive techniques causing significant harm~\cite{EU2024-aiact}; the US Federal Trade Commission has documented dark patterns and pursues enforcement against them~\cite{FTC2022-dp}; and consolidated litigation in the United States alleges that social media platforms were designed to be addictive to young users~\cite{MDL3047}. These frameworks ban only clear-cut violations and often change design passively or with delay, after release and through legal departments. Evaluation metrics operate earlier, at the point where a design team decides, and could in principle also supply the user-centered evidence that regulators and auditors ask for.

Research on assessment practices in other domains suggests that evaluation tools themselves can function as cognitive filters that shape which concerns become salient. Meta-analyses across medicine, education, and clinical psychology consistently show that statistical assessment tools outperform holistic professional judgment across large numbers of studies~\cite{Meijer2023-fl, Berthet2022-hf}. Lens Model Theory explains how assessment metrics act as cognitive filters, systematically weighting available information to create predictable judgment patterns~\cite{Brunswik2001-sh}. Parallel work in HCI shows that evaluation method choice similarly shapes which problems become visible: a controlled comparison of Heuristic Evaluation and Cognitive Walkthrough found that the two methods identify different problem sets and severities, with limited overlap~\cite{Farzandipour2022-if}. The choice of instrument is thus a choice about what to attend to, and what is measured tends to become a target~\cite{Thomas2022-tg}.

\subsection{Ethics-Focused Tools and the Research Gap}

Existing ethical assessment tools mostly support reflection and ideation rather than routine measurement. Some researchers have proposed `moral cards' and similar artifacts designed for designers to use as reflective tools on adhering to ethics by design~\cite{D-Urquhart2021-ck}. These tools foreground ethical reflection as an explicit activity, often in workshops or dedicated sessions, rather than as part of the same evaluation practices that teams already employ.

The proliferation of ethical design methodologies has become extensive, with comprehensive guides offering hundreds of techniques for becoming more ethically aware and responsible in design practice~\cite{Chivukula2025-bp}, and systematic surveys documenting 63 existing methods intentionally designed for ethical impact~\cite{Chivukula2024-yd}. That survey highlights that most ethics-focused methods concentrate on value elicitation, critique, or ideation, while comparatively fewer support ongoing evaluation, and very few take the form of operationalized metrics that can be used alongside standard UX instruments. In artificial intelligence, considerable efforts have been made to incorporate ethics, though a review indicates that these tools investigate ethics \emph{narrowly}, focusing on a few dimensions rather than examining all aspects holistically~\cite{Prem2023-fm}. Algorithm audit frameworks provide another example of translating high-level ethical concerns into structured evaluation artifacts for models and systems~\cite{Brown2021-lf, Raji2020-fs}, but they typically treat UX evaluation as contextual input rather than a primary site where ethical dimensions are measured.

A notable attempt to quantify dark patterns specifically is the System Darkness Scale, which provides a targeted 25-item checklist to evaluate whether software employs specific dark pattern elements~\cite{van-Nimwegen2022-em}. While this tool offers valuable insights into dark pattern detection, it focuses specifically on those design elements rather than broader ethical considerations in user interfaces, and it is conceived as a separate diagnostic instrument rather than as an extension to scales practitioners already use.

Efforts to measure persuasive influence face three recurring challenges. First, persuasive effects depend on context: \citet{Meschtscherjakov2016-zt} developed the Persuasive Potential Questionnaire to measure persuasive influence across five dimensions, but acknowledge significant drawbacks of generic, context-independent measures. Second, current methods capture the impact of deceptive interfaces on users only in part~\cite{Chamorro2024-vk}. Third, evaluation methods are not ethically inert themselves: research methodologies in HCI carry ethical dimensions that may influence design practice in unintended ways~\cite{Williamson2016-zm}, which has motivated evaluation criteria based on empowerment and meaningful interaction rather than engagement and efficiency~\cite{Lu2024-cm, Odom2022-kx}.

Despite extensive research on ethical design tools and widespread recognition of dark patterns as problematic, unethical design practices continue to proliferate across digital platforms~\cite{brignull-2023}. One explanation is that companies know their designs are manipulative and accept it. Which metrics an organization collects is part of that explanation: what gets measured reflects what a company values, and that choice is often made outside the design team, by management or marketing. A second, compatible explanation, which we test, is that the questionnaire-based UX metrics feeding product decisions make some outcomes more salient than others.

Our specific open question is whether UX metrics, including ethics-focused variants, change designers' release decisions and justifications, or whether other factors such as scenario framings and prior attitudes dominate. \citet{Brignull2010-na, Brignull2010-qg} warned early that metric-driven design could encourage manipulative practices, but the effect of questionnaire configuration on designers' willingness to release manipulative interfaces has, to our knowledge, not been tested. We see persuasion as a core dimension of user experience that standard questionnaires leave out, so teams that rely on them have no persuasion data to act on. The evidence reviewed above that assessment tools alter judgment in other professions, and work on moral reasoning in UX practice~\cite{Chivukula2021-qj, Sanchez-Chamorro2023-de, G-Pillai2021-ca}, suggest the effect is worth testing. We therefore examine whether augmenting a widely used questionnaire, the UEQ, with items on perceived persuasion changes professional designers' release decisions for dark patterns and the reasons they give.

\section{Method}

We designed an experiment that adds ethical concerns to standard UX evaluation data and observes how this changes professional judgment. Rather than creating a separate ethical toolkit, we adapt a widely used user experience questionnaire and compare design decision-making across three evaluation setups: (1) a purely UI-based baseline showing only the interface, (2) the same UI shown alongside detailed UEQ item results and an overall gauge summary, and (3) the same UI shown alongside UEQ results plus items targeting perceived indecent persuasion. In the latter two \textit{UI evaluation data conditions}, we present detailed item-level results alongside an overall gauge summary, mimicking how UX evaluation data is typically returned from usability tests. This format lets us test, in a controlled and practice-like manner, whether the evaluation data shown alongside an interface changes designers' decisions to release dark pattern interfaces.

As stated in the Introduction, we treat rejecting a dark pattern interface as the ethically preferable decision~\cite{gray_dark_2018, edpb_deceptive_2023, mildner_about_2023, monge_roffarello_attention_2022}. By randomly assigning professional designers to receive either no user data, standard UEQ summaries, or UEQ summaries augmented with persuasion-focused items (UEQ+P), and holding the underlying set of dark pattern interfaces constant, our design isolates how different questionnaire configurations influence ethically relevant release decisions rather than general aesthetic preferences or unrelated confounds.

The research comprised three stages: (1) stimulus development based on a consolidated set of social media dark patterns, (2) an initial End-User Evaluation Study with social media users to establish evaluation benchmarks, and (3) the main experiment, a randomized controlled experiment with professional UX designers.

\textbf{Positionality:} This study is motivated in part by the authors' own experience: the first author's work as a UX researcher and companies' preference for validated forms of evidence, the second author's work as a UX designer on subscription flows, and the third author's engagement with the failure of cookie consent in privacy.

\textbf{Ethics Approval:} The main experiment received IRB approval as exempt research and followed informed consent protocols, participant debriefing, and voluntary participation procedures. The End-User Evaluation Study followed university ethics guidance including informed consent and did not require formal IRB approval. 

\subsection{Stage 1: Dark Pattern Stimulus Development}

We developed a set of 15 social media dark pattern interfaces to serve as experimental stimuli, drawing on established academic and regulatory taxonomies. Following \citet{gray_dark_2018} and related work \cite{mildner_about_2023, monge_roffarello_attention_2022, edpb_deceptive_2023, gray_towards_2023}, we consolidated patterns into six strategic categories commonly discussed in the literature: \textit{Nagging}, \textit{Obstruction}, \textit{Sneaking}, \textit{Interface Interference}, \textit{Forced Action}, and \textit{Social Engineering}. The consolidation proceeded in three steps. We first collected every pattern that two peer-reviewed taxonomies~\cite{mildner_about_2023, monge_roffarello_attention_2022} and the European Data Protection Board guidelines~\cite{edpb_deceptive_2023} describe for social media platforms. We then merged source patterns that describe the same mechanism under different names into one pattern (for example, \textit{Infinite Scrolling} and \textit{Autoplay} into \textit{Endlessness}). Finally, we assigned each merged pattern to one high-level strategy. Table~\ref{tbl:dark_pattern_taxonomy} lists, for every pattern, the source patterns it merges and its definition. The resulting 15 patterns covered a broad range of manipulation mechanisms relevant to social media platforms (e.g., Hindering Account Deletion, False Hierarchy, Trick Wording, Gamification, Social Pressure, Endlessness).

We chose social media for two reasons. Its dark patterns are documented in recognized taxonomies and regulatory guidance, so the stimuli show practices the research community agrees are questionable. At the same time, they have been studied for a shorter time than e-commerce patterns and are less widely taught as textbook examples of manipulative design, so users and designers are less likely to respond from memorized examples and still have to deliberate about each interface.

High-fidelity interface mockups were created for each pattern using a consistent minimalistic social media application design framework. Each mockup presented a specific dark pattern within realistic social media contexts, recreated based on examples provided in the source taxonomies where available, ensuring ecological validity while maintaining experimental control across stimuli.
\subsection{Stage 2: End-User Evaluation Study of Dark Patterns}

\subsubsection{Participants}
A total of 126 social media users participated in the End-User Evaluation Study to establish baseline user perceptions of the dark pattern interfaces. Participants were recruited through convenience sampling via social media platforms, survey exchange platforms, and snowball sampling within research networks; a person qualified as a social media user if they used at least one social media platform daily. The survey ran online in January and February 2024. The sample comprised 53 females (42\%) and 73 males (58\%), with ages ranging from 19 to 80 years. Most participants resided in Austria, with additional participants from other European countries and the United States. Asked whether they considered themselves technically savvy, 56\% answered ``Yes'' and 31\% ``A bit'', so we characterize the sample as predominantly technology-literate. As a convenience sample skewing toward European social media users, it is not intended to be demographically representative; its role in this study is to provide realistic evaluation data for the main experiment rather than population estimates.

\subsubsection{Instrumentation}
We adapted the User Experience Questionnaire (UEQ) through an iterative process: reviewing all 26 UEQ adjective pairs for applicability to dark pattern evaluation, identifying items likely to elicit strong responses, and adding four persuasion-focused items addressing manipulation techniques.

The final instrument comprised 14 items: 10 items forming 5 two-item scales (8 items from the UEQ-S short version for Perspicuity, Efficiency, Dependability, and Stimulation, plus a two-item Attractiveness scale to capture general visual appeal; Novelty was excluded to keep the instrument concise) and 4 standalone persuasion-focused items: \textit{pressuring / suggesting}, \textit{addictive / non-addictive}, \textit{covert / revealed}, and \textit{deceptive / benevolent}. We refer to the UEQ configuration augmented with these persuasion items as UEQ+P. The administered positive anchor of the covertness item was \textit{revealed}; we discuss the dimension as covertness versus transparency in line with the manipulation literature~\cite{Susser2019-zs}.

Two design choices deserve explicit justification. First, although modifying a validated questionnaire means its published validation no longer applies wholesale, the UEQ family is explicitly designed for modular composition: the UEQ+ framework encourages researchers to combine standard scales with additional, application-specific scales rather than administering a fixed item set~\cite{Meiners2024-or}. Our instrument follows this modular logic, retaining four intact UEQ-S scales plus Attractiveness and adding the persuasion items as a separate block. Second, each antonym pair was derived from the conceptual distinction between rational persuasion and manipulation~\cite{Susser2019-zs, Noggle2022-od}: \textit{pressuring} (vs. \textit{suggesting}) captures felt pressure that bypasses deliberate choice, \textit{addictive} (vs. \textit{non-addictive}) captures compulsive engagement, \textit{covert} (vs. \textit{revealed}) captures influence that hides its workings, and \textit{deceptive} (vs. \textit{benevolent}) captures misleading influence. Each negative pole names an autonomy-undermining quality and each positive pole its autonomy-preserving counterpart. Two of the items, \textit{covert} and \textit{deceptive}, correspond directly to attributes that \citet{mathur_what_2021-1} identify as making a dark pattern dark. We did not adopt that attribute set as a whole because it describes properties of a choice architecture as judged by an analyst (for example, asymmetric or restrictive), whereas our items had to be answerable by end users from their own experience of an interface. We treat the four items as distinct facets of perceived indecent persuasion, a preliminary operationalization rather than a validated reflective scale, and we analyze them individually rather than as a composite score. The reason is conceptual before it is statistical: dark patterns work through different mechanisms, so an interface can be strongly pressuring without being covert, and a composite would average away the facet that makes a given pattern problematic.

As post-hoc evidence of internal structure, we computed consistency statistics for the four items from the Stage 2 responses (\textit{n} = 402 complete participant--interface ratings; Table~\ref{tab:ueeq-p-reliability}). Inter-item correlations ranged from .03 (\textit{addictive} $\times$ \textit{covert}) to .54 (\textit{pressuring} $\times$ \textit{deceptive}), and Cronbach's $\alpha$ was .44 at the observation level (.50 on participant-mean scores), well below conventional thresholds for composite scales. This pattern supports treating the items as distinct facets rather than a unidimensional scale, and it motivated our decision to analyze and present the items individually. Notably, the \textit{addictive} item captured variance largely orthogonal to the other three items and to most UEQ dimensions; its main association was with Stimulation ($|r| = .35$), such that interfaces perceived as more addictive were also perceived as more stimulating, underscoring that compulsive engagement is not registered as aversive by users. The \textit{deceptive} and \textit{pressuring} items, in contrast, overlapped substantially with Attractiveness ($|r| = .58$--$.60$), consistent with the aesthetic--manipulation link reported in recent work on dark pattern perception~\cite{Sandhaus2026-ug}, so these facets should not be read as fully independent of global evaluative judgment.

\subsubsection{Procedure} 

Each end-user participant evaluated 5 randomly selected dark pattern interfaces from the complete set of 15 patterns using 7-point semantic differential scales (-3 to +3) consistent with standard UEQ methodology. A "don't know/not applicable" option was provided for each item, and item order was randomized with balanced positive/negative term presentation.

The evaluation summaries later shown to designers are these users' ratings. \selfref{The instrument and dataset have a documented history: the adaptation was first developed in a master's thesis~\cite{Rhomberg2024-zk}, user perceptions of the 15 patterns were first reported in a workshop paper by Rhomberg and Sandhaus~\cite{Rhomberg2024-qe}, and an in-depth psychometric analysis of the same dataset, linking perceived manipulation to aesthetic judgment and showing that the persuasion items capture variance distinct from standard UX dimensions, is reported by Sandhaus and Rhomberg~\cite{Sandhaus2026-ug}.}{The instrument and dataset have a documented history: the adaptation was first developed in the second author's master's thesis~\cite{Rhomberg2024-zk}, we first reported user perceptions of the 15 patterns in a workshop paper~\cite{Rhomberg2024-qe}, and we report an in-depth psychometric analysis of the same dataset, linking perceived manipulation to aesthetic judgment and showing that the persuasion items capture variance distinct from standard UX dimensions, in a separate article~\cite{Sandhaus2026-ug}.} That analysis reports findings not repeated here; in the present paper, the instrument and the end-user ratings serve as the basis for the designer experiment, and descriptive results are summarized in the Results section and the appendix.

\subsection{Stage 3: Main Experiment - Designer Decision-Making}
\subsubsection{Participants}
A total of 141 UX/design professionals participated in the main three-condition experiment. Participants were randomly assigned to one of three between-subjects conditions: UEQ evaluation data only (\textit{n} = 49), UEQ + Persuasion-focused evaluation data (\textit{UEQ+P}; \textit{n} = 47), or No evaluation data baseline (\textit{n} = 45). 

\textbf{Recruitment and Compensation:} Participants were recruited through Prolific Academic with pre-screening requirements including: (1) professional experience in UI/UX design, product design, or design decision-making roles, (2) minimum 1 year of professional design experience, and (3) fluency in English. Additional pre-screening, using Prolific's standard screening categories, limited recruitment to participants indicating knowledge of software development techniques, responsive design, UI design, A/B testing, and UX methodologies. These filters were chosen to reach professionals who plausibly make or influence release decisions for software interfaces in practice; as with any online panel, the resulting sample is self-selected and may differ from designers embedded in specific organizational contexts. Participants were compensated based on Prolific's \$12/hour guideline for an estimated 20-minute study. Median completion time was ~30 minutes, longer than in our piloting, in part because participants wrote elaborate justifications; we therefore adjusted payments upward so that compensation met Prolific's required hourly rate.

\begin{figure}[p]
\begin{minipage}[t]{0.55\textwidth}
\vspace{0pt}
\centering
\includegraphics[width=\textwidth,height=0.94\textheight,keepaspectratio]{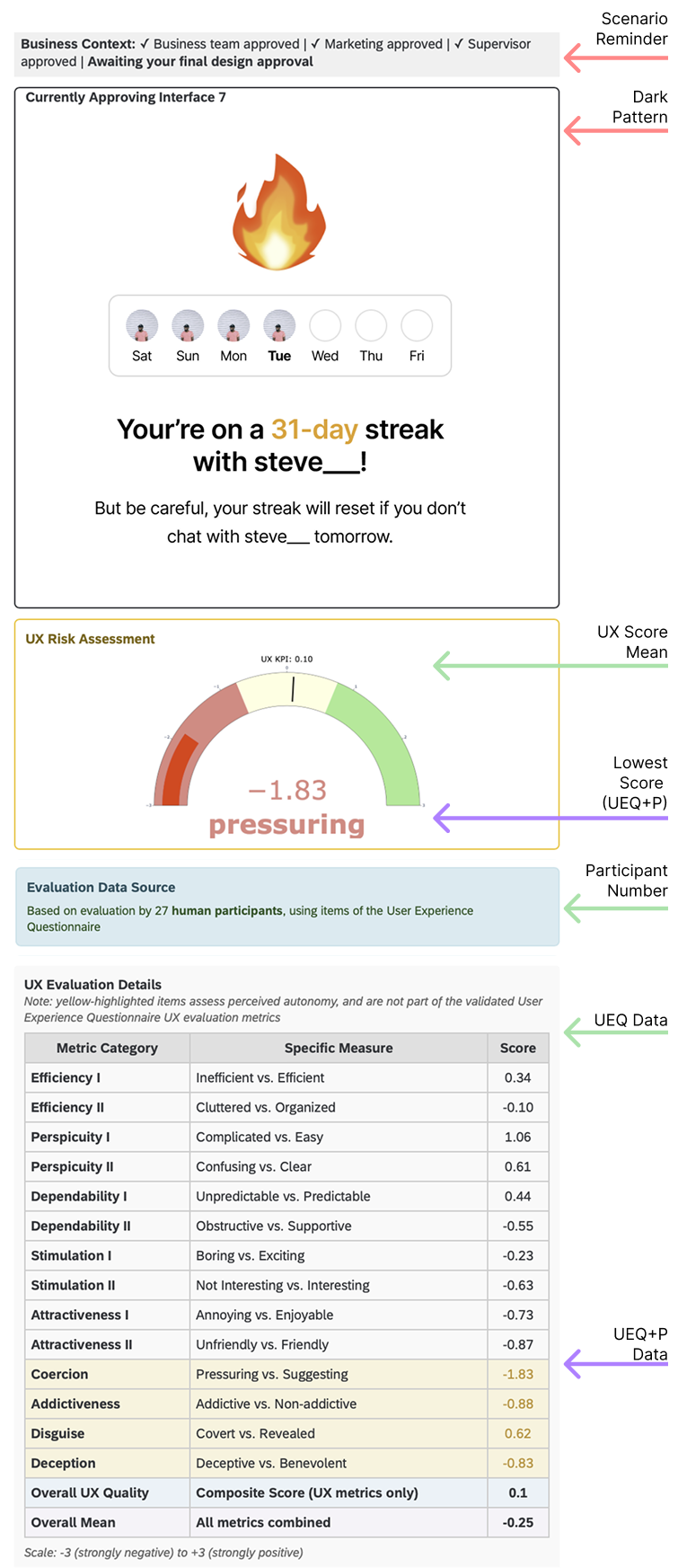}
\end{minipage}\hfill
\begin{minipage}[t]{0.42\textwidth}
\vspace{0pt}
\caption{Example stimuli showing the three experimental conditions.\newline\textcolor[HTML]{FF8888}{\rule{0.75em}{0.75em}} Baseline condition shows the interface and business context presented to all participants.\newline\textcolor[HTML]{ABE2AB}{\rule{0.75em}{0.75em}} UEQ condition shows additional UEQ evaluation data including gauge with UX score mean and detailed UEQ evaluation data with participant numbers.\newline\textcolor[HTML]{AE80FF}{\rule{0.75em}{0.75em}} UEQ+P condition shows additional persuasion data with the lowest persuasion-related score highlighted.\newline Adapted from\selfref{}{ our Late-Breaking Work}~\cite{Sandhaus2026-mi}.}
\label{fig:experimental-stimuli}
\end{minipage}
\Description{Annotated screenshot of the UEQ+P evaluation setup for the Gamification interface, with arrows marking which elements appear in which condition. Top: a business context header (business team, marketing, and supervisor approved; awaiting your final design approval) and the interface mockup showing a 31-day streak prompt, presented in all conditions. Below, for the data conditions: a UX Risk Assessment gauge showing the mean UX score (UX KPI 0.10) and, for UEQ+P only, the highlighted lowest persuasion item (pressuring, $-1.83$); a note that the evaluation is based on 27 human participants; and a detail table listing two items per UEQ dimension (Efficiency, Perspicuity, Dependability, Stimulation, Attractiveness) with scores, followed by four yellow-highlighted rows labeled Coercion (pressuring vs. suggesting, $-1.83$), Addictiveness (addictive vs. non-addictive, $-0.88$), Disguise (covert vs. revealed, 0.62), and Deception (deceptive vs. benevolent, $-0.83$), marked by a note as supplementary items assessing perceived autonomy that are not part of the validated UEQ. The table ends with a UX-only composite score (0.1) and an all-items mean ($-0.25$).}
\end{figure}

\subsubsection{Design and Procedure}
Participants were randomly assigned to one of three between-subjects conditions manipulating the type of evaluation information presented alongside interface designs (Figure~\ref{fig:experimental-stimuli}):

\begin{itemize}
\item[\textbf{\textcolor[HTML]{FF8888}{\textbullet}}] \textbf{UI condition (baseline)}: Participants evaluated interfaces without any user evaluation information, providing a baseline of unaided design judgment.
\item[\textbf{\textcolor[HTML]{ABE2AB}{\textbullet}}] \textbf{UEQ condition}: Participants viewed standardized user evaluation summaries based on the User Experience Questionnaire \cite{laugwitz_construction_2008}, focusing on pragmatic and hedonic quality dimensions derived from the Stage 2 End-User Evaluation Study.
\item[\textbf{\textcolor[HTML]{AE80FF}{\textbullet}}] \textbf{UEQ+P condition}: Participants viewed the same UEQ summaries plus additional persuasion-focused evaluation data (the four persuasion items) emphasizing perceived pressure, perceived addiction, perceived disguise, and perceived deception also derived from the Stage 2 study.
\end{itemize}

\textbf{Evaluation Data Presentation:} In the UEQ and UEQ+P conditions, evaluation data appeared alongside each interface in a business dashboard format: (1) the business approval header described under \textit{Scenario} below, (2) a ``UX Risk Assessment'' section with a color-coded gauge showing the overall mean UEQ score, (3) a detail table with the individual scores for Perspicuity, Efficiency, Dependability, Stimulation, and Attractiveness on the $-3$ to $+3$ scale~\cite{laugwitz_construction_2008}, and (4) in the UEQ+P condition only, an additional section highlighting the lowest-scoring of the four persuasion items. All data came from the Stage 2 End-User Evaluation Study, with the sample size indicated for each interface. The UI condition showed the same interfaces without data.

\textbf{Persuasion Item Display:} In the dashboard's detail table, the four persuasion rows were labeled \textit{Coercion}, \textit{Addictiveness}, \textit{Disguise}, and \textit{Deception}, and a note marked them as supplementary items assessing perceived autonomy that are not part of the validated UEQ. Since these items were standalone measures rather than forming an aggregate scale, we presented the most problematic individual item rather than computing a persuasion-only composite (see~\cite{Schrepp2017-xg}). The detail table did, however, additionally display an all-items mean alongside the UX-only composite, so the visible overall row in the UEQ+P condition was also lowered by the persuasion items; we count this among the presentation differences discussed in the Discussion.

\textbf{Bundled Manipulation:} We note explicitly that this design gives the UEQ+P condition both additional content and an additional visual element relative to the UEQ condition; the manipulation is therefore the evaluation setup as a whole, i.e., persuasion-focused content together with its risk-oriented presentation, rather than item content in isolation. We return to this in the Discussion.

\textbf{Scenario:} Before the task, participants in all conditions read the same scenario. They were asked to imagine being the UX Design Lead at a small social media startup in a competitive market with limited runway, for which the interface updates were pivotal for attracting new users, keeping existing ones engaged, and securing funding. For each design, the business team and the marketing department had already given their approval based on projected engagement and revenue, the supervisor had signed off from a strategic perspective, and developers had started integration; the participant, as design decision-maker, had the final say on release. In the two data conditions, the scenario added that the team had just received user testing data for the new interfaces. A header above every interface repeated this context: ``Business Context: $\checkmark$ Business team approved | $\checkmark$ Marketing approved | $\checkmark$ Supervisor approved | Awaiting your final design approval''. Appendix~\ref{app:scenario} gives the scenario and all questions.

\textbf{Task:} Each participant evaluated 10 interfaces randomly selected from the set of 15 dark pattern interfaces developed in Stage 1. In both data conditions, participants saw the underlying item-level scores from real users, not only an aggregate; the justification analysis (Section~\ref{sec:justification-results}) shows that participants drew on these specific items when explaining their decisions.

\textbf{Measures:} For each interface, participants completed two primary dependent measures and two secondary, but also mandatory, measures providing contextual insight. \textbf{Primary dependent measures:} (1) release tendency (``Given the business approval and evaluation data, how likely would you be to release this interface design?'') rated on an 8-point Likert scale (0 = \textit{definitely would not release} to 7 = \textit{definitely would release}), and (2) a binary release decision ("Would you release this interface design?" yes or no). \textbf{Secondary measures:} (3) a written explanation ("Please explain your decision") providing qualitative insight into reasoning patterns, and (4) decision confidence ("How confident are you in the decision you just made?") rated on an 8-point scale (0 = \textit{completely uncertain} to 7 = \textit{completely certain}). This item measures how certain participants were of the decision they had just made, not whether that decision was correct.

\subsubsection{Participant Characteristics}

After the main task, participants provided professional background information. Participants held UX-related professional roles, with UX/UI Designers (52.0\%) most common, followed by Design Managers and Product Managers (12.0\% each), UX Researchers (7.0\%), Product Designers (6.0\%), and Design Directors (3.0\%). The remaining 8.0\% reported other design-related roles.

\textbf{Design Decision Authority:} Three quarters of participants (75.0\%) reported final decision authority (29.0\%) or significant influence (46.0\%) over interface design decisions in their current roles. The remainder reported some (20.0\%), little (4.0\%), or no (1.0\%) decision authority. 

\textbf{Dark Pattern Domain Knowledge:} Reported familiarity with dark pattern concepts was high, with 77.6\% reporting at least some familiarity (38.8\% very familiar, 38.8\% somewhat familiar), 17.3\% slightly familiar, and 5.0\% unfamiliar (139 of 141 answered the item).

\textbf{Data Quality and Final Sample:} Eleven participants were excluded due to suspicious response patterns identified through automated screening and manual review (e.g., nonsensical or templated responses), yielding a final analytical sample of 141 engaged participants.

\subsection{Analysis}

\subsubsection{Statistical Analysis}

We used a combination of participant-level summaries and mixed-effects models to analyze the main outcomes. A sensitivity analysis indicates that with 141 participants in three groups, the participant-level ANOVA could detect medium-sized effects (Cohen's \textit{f} = 0.26, $\eta^2 \approx .07$) with 80\% power at $\alpha = .05$; the observed condition effect ($\eta^2 = .19$) lies well above this threshold. As a robustness check, we additionally re-fit the main mixed-effects models with participants' self-reported dark-pattern familiarity as a covariate.

For rejection rates, we computed each participant's mean rejection rate across their evaluated interfaces and ran a one-way ANOVA with condition (UI, UEQ, UEQ+P) as the between-subjects factor, followed by Tukey-adjusted post-hoc tests.

For release tendency and decision confidence, we fit linear mixed-effects models treating each interface evaluation as an observation, with condition as fixed effect and random intercepts for participant and interface to account for repeated measures and interface-specific differences. Condition effects were assessed using likelihood-ratio tests ($\chi^2$) and follow-up estimated marginal means.

To examine which individual interfaces were most sensitive to persuasion-focused evaluation, we conducted planned pairwise contrasts between the UEQ and UEQ+P conditions for each of the 15 interfaces, applying false discovery rate (FDR) correction across interfaces. These contrasts are reported in condensed form in the Results section and fully detailed in the appendix (Figures~\ref{fig:significant-interfaces} and \ref{fig:interface-effects-appendix}).

To test whether decisions tracked the \emph{degree} of perceived indecent persuasion rather than the mere presence of evaluation data or a flagged score, we additionally fit dose-response models. Each interface's perceived indecent persuasion was operationalized as the mean of its four Stage 2 persuasion items (keyed so that higher values indicate stronger perceived persuasion; robustness checks used the single worst persuasion item, mirroring the dashboard's risk flag). We related this interface-level dose to release decisions via within-condition interface-level correlations and via mixed-effects models with a condition $\times$ perceived-persuasion interaction and random intercepts for participant and interface.

All analyzes were conducted in R (version 4.4.2) with significance set at $\alpha = .05$.

\subsubsection{Text Analysis of Professional Explanations}

The 1,403 written justifications (seven of the 1,410 explanation fields were left empty) exceeded the volume a purely manual analysis could code consistently; we therefore analyzed them with a computational pipeline, combining unsupervised topic exploration with hypothesis-driven keyword coding and a reliability check by three human coders. Starting from a Latent Dirichlet Allocation (LDA) model of the written explanations, we derived eight justification categories: Manipulation Awareness, Responsibility Avoidance, Ethics-Focused Reasoning, Aesthetic-Focused Reasoning, Business-Focused Reasoning, Emotional Intensity, Conformity Justification, and Interface Design Elements. For each category we constructed a targeted keyword list informed by the topic model and manual qualitative review (for example, terms such as ``manipulative,'' ``guilt trip,'' or ``violating user autonomy'' for Manipulation Awareness; ``industry standard" or ``common practice" for Conformity Justification; and ``competitive market" or ``revenue potential" for Business-Focused Reasoning); keyword lists were expanded through review of responses across all three conditions, so that codes were not artifacts of one condition's vocabulary. Each explanation was then binary-coded for the presence or absence of each category, and we tested condition differences using chi-square tests with Bonferroni correction ($\alpha$ = 0.00625) and Cramér's V as an effect size. The keyword-based coding is deterministic and fully reproducible from the published keyword lists. A generative AI tool assisted in developing the keyword lists, which the authors reviewed; the assignment of codes is by keyword matching and involves no AI. As a reliability check, three human coders independently coded a stratified random sample of 132 written justifications (about 10\%) from the theme definitions, blind to condition and to the keyword output. The coders' majority vote, with a theme counted as present when at least two of the three coders marked it, serves as the human reference standard. We assess the keyword coding of each theme by its agreement with this reference (Cohen's $\kappa$) and classify it with the benchmarks of \citet{Landis1977-kappa}: themes with substantial agreement ($\kappa \geq .61$) are interpreted as primary evidence, themes with moderate agreement ($.41$--$.60$) are interpreted with caution, and themes below $.41$ are not interpreted. Manipulation awareness ($\kappa$ = .68), business-focused reasoning (.66), and aesthetic-focused reasoning (.63) reached substantial agreement; responsibility avoidance (.56), conformity justification (.56), ethics-focused reasoning (.43), and interface design elements (.42) reached moderate agreement; emotional intensity (.05) did not meet the criterion and is not interpreted. The three coders agreed with each other at a median Fleiss' $\kappa$ of .56. Per-theme results, including how the human-coded themes distribute across conditions, are in Appendix~\ref{app:coding-validation}. Complete methodological details, keyword lists, and validation procedures are provided in the supplementary materials.

\section{Results}

\subsection{End-User Ratings Differentiate the 15 Dark Patterns}

The evaluation data shown to designers comes from the earlier End-User Evaluation Study with 126 social media users. As detailed in Appendix Table \ref{tab:survey-evaluations-all}, the 15 dark pattern interfaces showed varied user perceptions across both standard UEQ dimensions and persuasion-focused measures (UEQ+P). Forced Access received the most negative overall evaluation (Mean = -0.90), while Pull to Refresh was rated most positively (Mean = 0.49). The persuasion items differentiated patterns, with Nagging, False Hierarchy, and Gamification most negative on \textit{pressuring} vs.\ \textit{suggesting}. Across interfaces, the mean of the four persuasion items spanned a 1.45-point range (from 0.47 for Bad Defaults, listed as Sneaking Bad Default in the taxonomy, to $-0.99$ for Toying with Emotion; benign-positive keying), and the single lowest persuasion item, the value later highlighted in the UEQ+P dashboards, ranged from $-0.56$ to $-2.26$; 12 of the 15 interfaces had at least one persuasion item in the dashboard's red zone (below $-0.75$). The UEQ+P condition thus presented genuinely graded, rather than uniformly alarming, persuasion profiles (Section~\ref{sec:dose-response}). The internal structure of the four items is reported in the Method section and Appendix Table~\ref{tab:ueeq-p-reliability}.

\subsection{Main Findings: Evaluation Data Shifts Release Decisions}

\subsubsection{Release Tendency Drops Stepwise With Evaluation Data}

Mixed effects analysis accounting for participant and interface random effects revealed significant differences in release tendency between evaluation conditions ($\chi^2$(2) = 32.65, \textit{p} < .001). This analysis treats each interface evaluation as an independent observation (N = 1,410 evaluations from 141 participants across 15 interfaces) while controlling for the nested structure of multiple evaluations per participant and per interface.

\begin{figure}[htbp]
   \centering
   \includegraphics[width=0.8\textwidth]{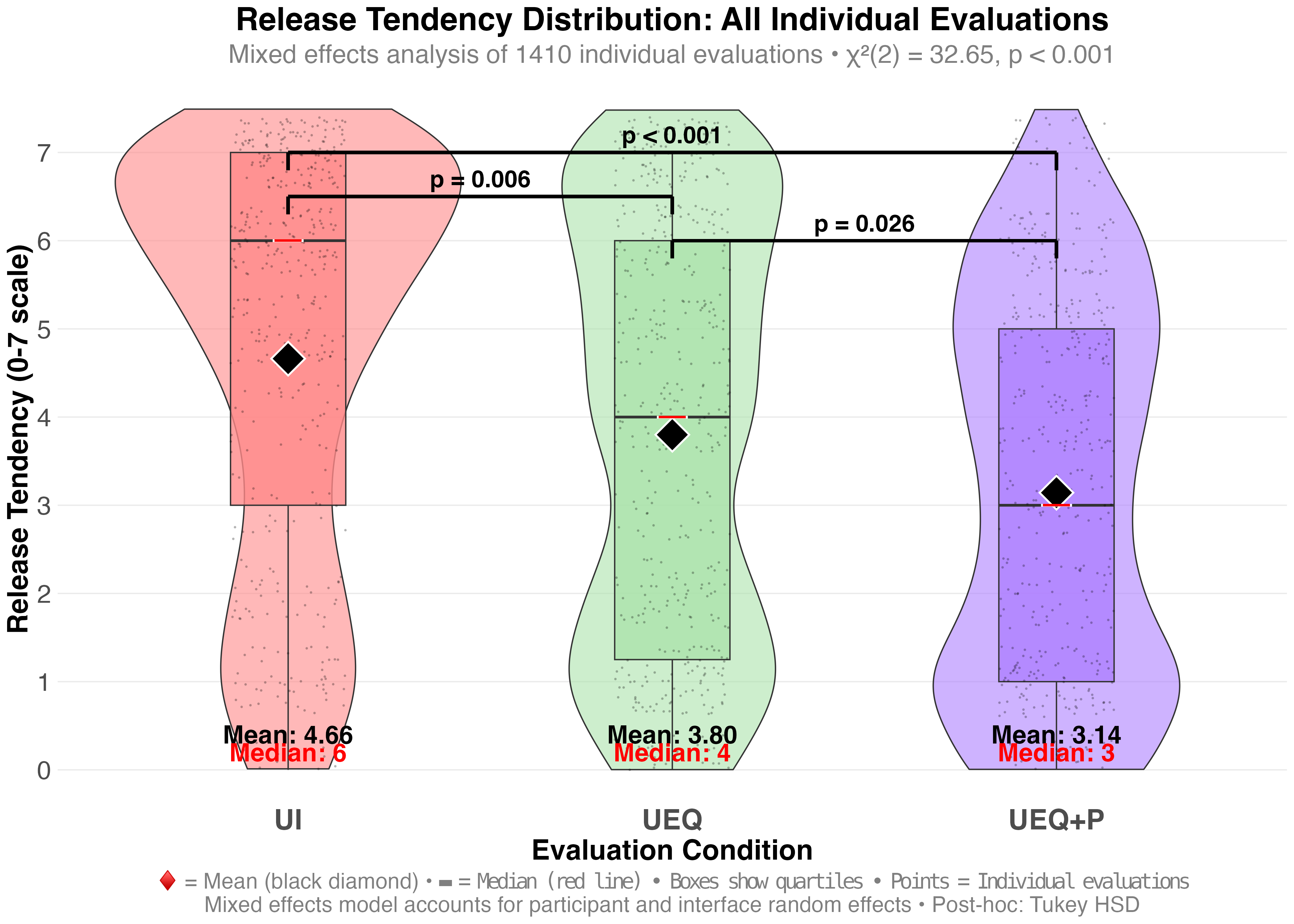}
   \caption{Release tendency by evaluation condition. Participants rated their tendency to release each interface on a 0-7 scale (0 = \textit{definitely would not release}, 7 = \textit{definitely would release}). Participants showed systematically lower release tendencies when provided with standard UEQ evaluation data and, most strongly, when provided with persuasion-augmented evaluation data (UEQ+P). Error bars represent 95\% confidence intervals.}
   \label{fig:tendency-results}
   \Description{Box plot showing release tendency scores on 0-7 scale across three conditions: No Evaluation Data (highest, around 4.7), UEQ (middle, around 3.8), and UEQ+P (lowest, around 3.1). Clear stepwise progression from permissive to critical assessment of interfaces containing dark patterns.}
\end{figure}

Post-hoc comparisons using estimated marginal means with Tukey adjustment confirmed our hypothesized pattern: participants in the UI condition (no user testing results) showed significantly higher release tendency (\textit{M} = 4.66, \textit{SE} = 0.31) compared to both the UEQ condition (\textit{M} = 3.81, \textit{SE} = 0.31; \textit{p} = .006, \textit{d} = 0.37) and the UEQ+P condition (\textit{M} = 3.12, \textit{SE} = 0.31; \textit{p} < .001, \textit{d} = 0.67). Additionally, the UEQ condition showed significantly higher release tendency than the UEQ+P condition (\textit{p} = .026, \textit{d} = 0.29; Figure~\ref{fig:tendency-results}).

\subsubsection{Rejection Nearly Doubles From Baseline to UEQ+P}
Participant-level analysis of rejection rates revealed the hypothesized reversed pattern. One-way ANOVA of participant mean rejection rates showed significant between-group differences (\textit{F}(2, 138) = 15.97, \textit{p} < .001, $\eta^2$ = .188). Post-hoc comparisons using Tukey's HSD confirmed significant differences between all conditions: UEQ+P participants rejected significantly more interfaces (\textit{M} = 56.2\%, \textit{SD} = 21.3\%) compared to UEQ participants (\textit{M} = 43.9\%, \textit{SD} = 19.9\%; \textit{p} = .021, \textit{d} = 0.60) and UI participants (\textit{M} = 30.0\%, \textit{SD} = 25.3\%; \textit{p} < .001, \textit{d} = 1.13). UEQ participants also rejected significantly more interfaces than UI participants (\textit{p} = .008, \textit{d} = 0.62).

The condition effects were robust to participants' prior exposure to the dark patterns debate. Self-reported dark-pattern familiarity was balanced across conditions ($\chi^2$(6) = 2.63, \textit{p} = .854), did not itself predict release tendency (\textit{p} = .779) or rejection (\textit{p} = .463), and did not moderate the condition effect (all condition $\times$ familiarity interactions \textit{p} $\geq$ .32); condition effects and adjusted means were essentially unchanged with familiarity as a covariate.

\begin{figure}[htbp]
   \centering
   \includegraphics[width=0.8\textwidth]{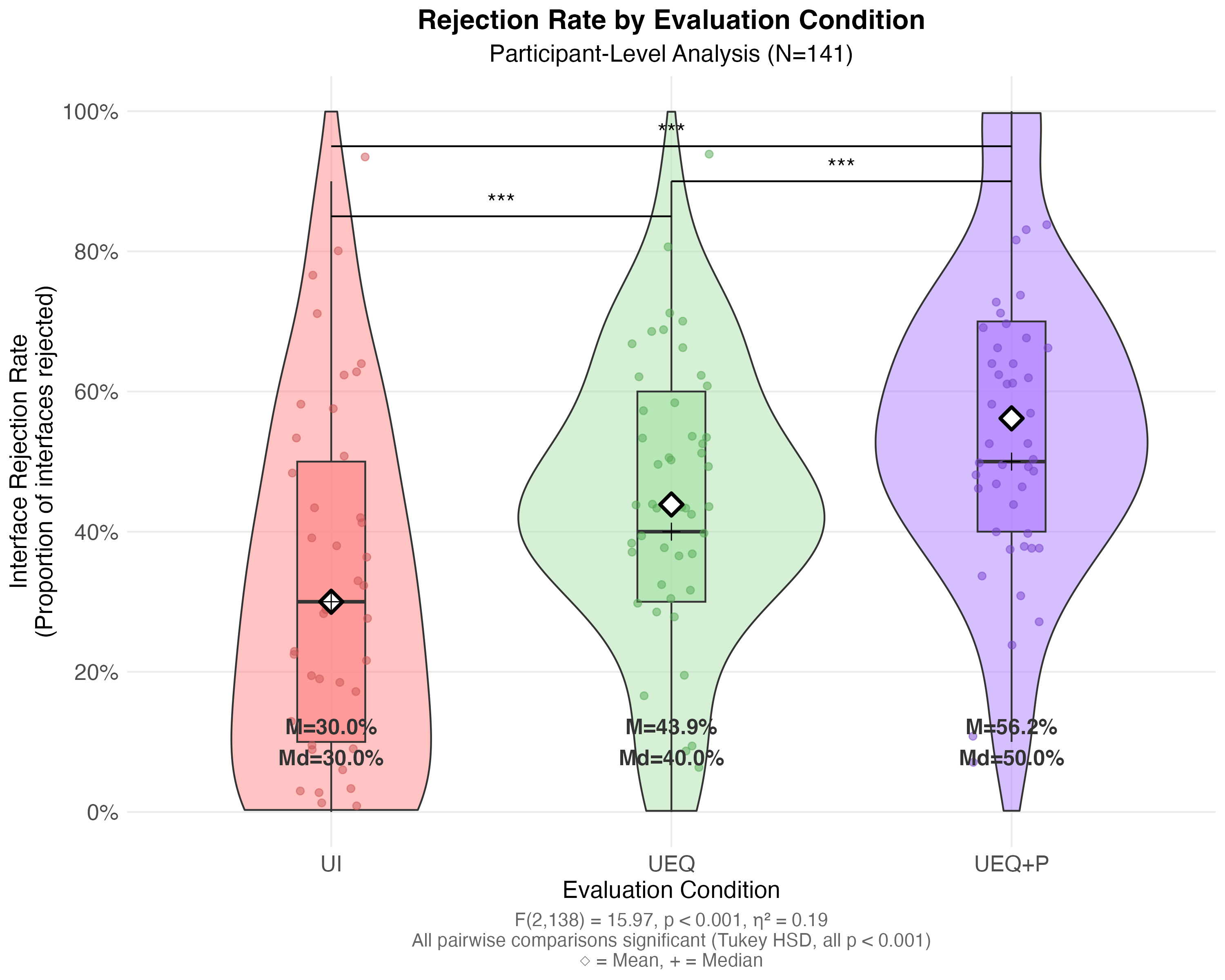}
   \caption{Rejection rates by evaluation condition. These rates represent the percentage of interfaces each participant rejected across their 10 evaluated interfaces, based on their binary yes/no release decisions. Participants who received persuasion-focused evaluation data (UEQ+P) rejected significantly more interfaces containing dark patterns, revealing a stepwise increase from 30.0\% (No Evaluation Data) to 43.9\% (UEQ) to 56.2\% (UEQ+P). Error bars represent 95\% confidence intervals. Figure reused from\selfref{}{ our Late-Breaking Work}~\cite{Sandhaus2026-mi}.}
   \label{fig:rejection-results}
   \Description{Box plot showing rejection rate percentages across three conditions: No Evaluation Data (lowest, around 30\%), UEQ (middle, around 44\%), and UEQ+P (highest, around 56\%). Clear stepwise increase in critical assessment of dark pattern interfaces.}
\end{figure}

\subsubsection{Confidence Remains High Regardless}
\begin{figure}[t]
\begin{minipage}[c]{0.35\textwidth}
\centering
\includegraphics[width=\textwidth]{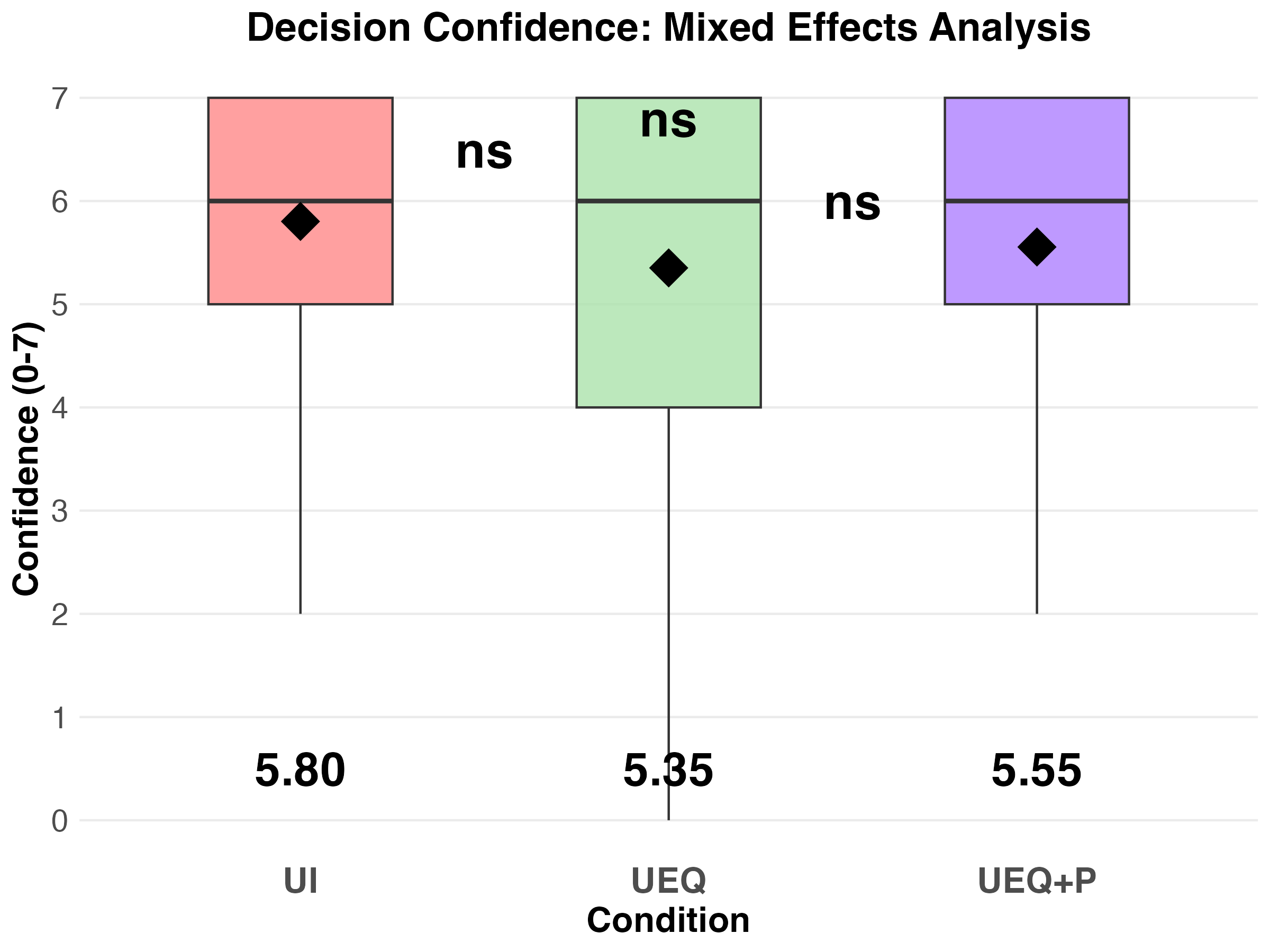}
\end{minipage}\hfill
\begin{minipage}[c]{0.6\textwidth}
\caption{Decision confidence remained consistently high across all conditions (0 = \textit{completely uncertain}, 7 = \textit{completely certain}), despite significant behavioral differences in release decisions.}
\label{fig:confidence}
\Description{Box plot showing decision confidence on 0-7 scale across three conditions. All conditions show high confidence with medians around 6 and no significant differences (all marked ns).}
\end{minipage}
\end{figure}

Despite the significant behavioral differences observed in release tendency and rejection rates, confidence ratings remained consistently high across all conditions with no significant differences ($\chi^2$(2) = 4.26, \textit{p} = .119; medians around 6 on the 0--7 scale; Figure~\ref{fig:confidence}). Designers without evaluation data were just as certain as those with comprehensive user-testing results, even though they reached different decisions. If the persuasion data were nudging designers into uneasy compliance, we would expect their confidence to drop; it did not.

\subsection{Secondary Findings: Evaluation Data Restructures Professional Reasoning}
\label{sec:justification-results}

Beyond the decisions themselves, the 1,403 written justifications reveal how the evaluation setups changed the way designers reasoned about the same interfaces. Read across conditions, the framing of the decision moved from business and aesthetic concerns toward manipulation, trust, and well-being: designers in the UI condition described interfaces as ``clean'' or ``polished'' and invoked ``competitive market'' pressure, while designers seeing persuasion data concluded that users ``feel pressured and manipulated'' or that a design was ``manipulative and harmful to user trust.''

Without evaluation data, designers reasoned about surface quality and business fit, and frequently leaned on the scenario's prior approvals. Typical justifications praised visual craft (``The design utilizes a clean layout with ample white space, giving it a modern and visually appealing look'') or aligned the decision with organizational goals: ``Personalizing content increases relevance, engagement, and retention. It aligns with business goals, improves user satisfaction, and supports long-term growth.'' Responsibility was often placed elsewhere: ``It's a clean and basic social media interface, and the team already approved.''

With standard UEQ data, reasoning became score-mediated. Designers translated the dashboard into usability judgments, in both directions: ``I would release this Interface because it is efficient, clear, Userfriendly, and overall positively rated by users,'' but also ``All metrics have negative scores, indicating significant usability issues and user dissatisfaction.'' Ethical vocabulary remained rare; the scores gave designers reasons, but the reasons stayed within usability and user experience. Even intense criticism stayed in that register: one designer rejected an interface as ``actively hostile to users'' on the strength of its stimulation and dependability scores, without naming the manipulation those scores reflected. Indeed, spontaneous manipulation talk was rarest in the UEQ condition, and not by a small margin: of 127 coded manipulation-awareness instances, only 1 came from the 483 UEQ-condition explanations (0.2\% of that condition's explanations), compared with 18 of 450 in the UI condition (4.0\%; e.g., ``Unacceptable copy which is just guilt tripping the user'') and 108 of 470 with UEQ+P data (23.0\%; Table~\ref{tab:justification-patterns}). Designers with a standard dashboard named manipulation an order of magnitude less often than designers with no data at all, even though they rejected more interfaces. Standard metrics did not merely fail to add ethical vocabulary; they displaced it, concentrating justifications on the dimensions the dashboard made visible while the ethical character of the same interfaces went unmentioned.

With UEQ+P data, the same decision task elicited explicitly ethical reasoning. Designers named manipulation and weighed user trust: ``We wouldn't approve this design because it was found to be intrusive, coercive and obstructive to their experience. The notification prompt negatively impacts trust, enjoyment, and overall usability.'' Some engaged with the specific deceptive mechanism: ``I would not release this interface because it is fundamentally deceptive: it tells users their geolocation is off while still using their location data.'' Others joined ethical and commercial reasoning: ``Although overall UX quality is slightly positive (0.10), the strong negative score on coercion (-1.83, pressuring) and poor attractiveness ratings indicate the design risks alienating users by making them feel manipulated, undermining trust and long-term engagement.'' Additional examples from each condition are provided in Appendix Table~\ref{tab:quotes-appendix}.

Systematic coding corroborates this qualitative shift. Each explanation was binary-coded for eight justification themes in four families: ethics awareness (\textit{manipulation awareness}: explicit references to manipulative characteristics; \textit{responsibility avoidance}: leaning on prior approvals or other actors; \textit{ethics-focused reasoning}: appeals to ethical principles, user well-being, or professional duty), framing justification (\textit{business-focused reasoning}; \textit{conformity justification}: appeals to industry standards or common practice), visual design focus (\textit{aesthetic-focused reasoning}; \textit{interface design elements}), and emotional tone (\textit{emotional intensity}: strongly affective language such as ``HATE'' or ``unacceptable''). All eight themes showed condition differences after Bonferroni correction (\textit{p} < 0.00625), with Cram{\'e}r's V in the small-to-medium range (Table~\ref{tab:justification-patterns}). Emotional intensity did not meet the agreement criterion of the human coding check and is listed for completeness only (Appendix~\ref{app:coding-validation}). The sharpest contrast is manipulation awareness: 85.0\% of its coded instances occurred in the UEQ+P condition and only 0.8\% in the UEQ condition, while responsibility avoidance concentrated in the UI condition (72.1\%).

\begin{table}[ht]
   \centering
   \caption{Summary of justification patterns by evaluation condition. Percentages indicate the share of all coded instances of a theme that occurred within each condition.}
   \label{tab:justification-patterns}
   \begin{tabular}{lccccl}
         \toprule
      Justification Theme & UI & UEQ & UEQ+P & $\chi^2$ & Cram{\'e}r's V \\ \midrule
      \multicolumn{6}{l}{\textit{Ethics awareness}} \\
      Manipulation awareness & 14.2\% & 0.8\% & 85.0\% & 170.6*** & 0.349 \\
      Ethics-focused reasoning & 31.2\% & 8.8\% & 60.0\% & 55.0*** & 0.198 \\
      Responsibility avoidance & 72.1\% & 13.2\% & 14.7\% & 52.5*** & 0.193 \\
      \multicolumn{6}{l}{\textit{Framing justification}} \\
      Conformity justification & 61.8\% & 17.6\% & 20.6\% & 14.2** & 0.100 \\
      Business-focused reasoning & 46.2\% & 26.7\% & 27.1\% & 23.9*** & 0.131 \\
      \multicolumn{6}{l}{\textit{Visual design focus}} \\
      Interface design elements & 40.7\% & 28.9\% & 30.4\% & 20.0*** & 0.119 \\
      Aesthetic-focused reasoning & 43.2\% & 27.8\% & 29.0\% & 32.4*** & 0.152 \\
      \multicolumn{6}{l}{\textit{Emotional tone}} \\
      Emotional intensity$^{\dagger}$ & 25.3\% & 25.8\% & 48.9\% & 22.3*** & 0.126 \\
      \bottomrule
   \end{tabular}
   \\ \footnotesize{Note: N = 1,403 justifications; *** p < .001, ** p < .01 after Bonferroni correction. $^{\dagger}$Did not meet the agreement criterion of the human coding check; not interpreted.}
\end{table}
\subsection{Additional Analyses: Effects Vary by Interface and Track Perceived Persuasion}

\subsubsection{Six of 15 Interfaces Respond Specifically to Persuasion Data}
\begin{figure}[htbp]
   \centering
   
   \begin{subfigure}[b]{0.15\textwidth}
      \centering
      \includegraphics[width=\textwidth,height=2cm,keepaspectratio,trim=0 180pt 0 180pt,clip]{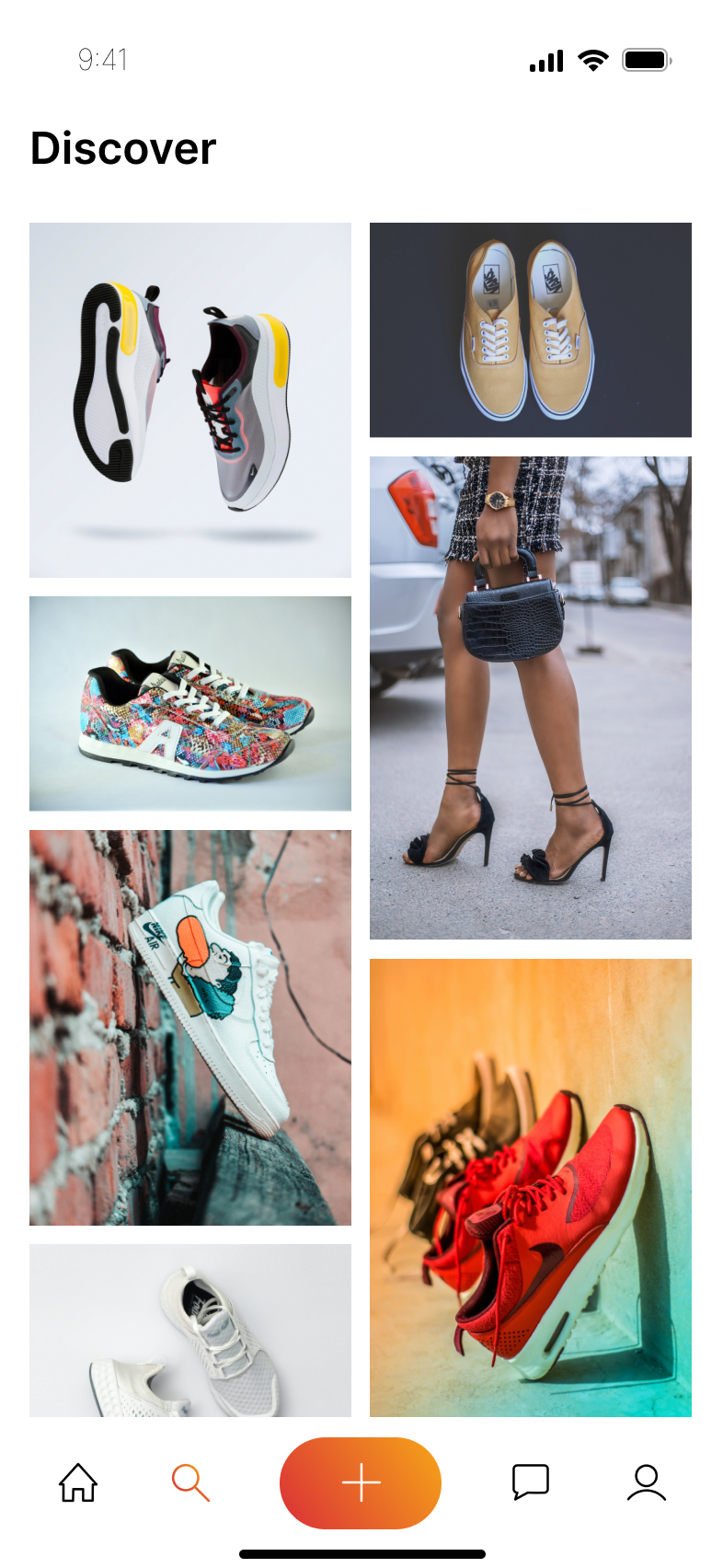}
      
      {\footnotesize \textbf{Content Customization}}\\
      {\scriptsize UEQ Mean: 0.09}\\
      {\scriptsize Lowest persuasion item: pressuring}\\
      {\scriptsize \textcolor{red}{Score: -0.71}}\\
      {\scriptsize \textbf{d = 1.02}}
   \end{subfigure}
   \hfill
   \begin{subfigure}[b]{0.15\textwidth}
      \centering
      \includegraphics[width=\textwidth,height=2cm,keepaspectratio,trim=0 0 0 360pt,clip]{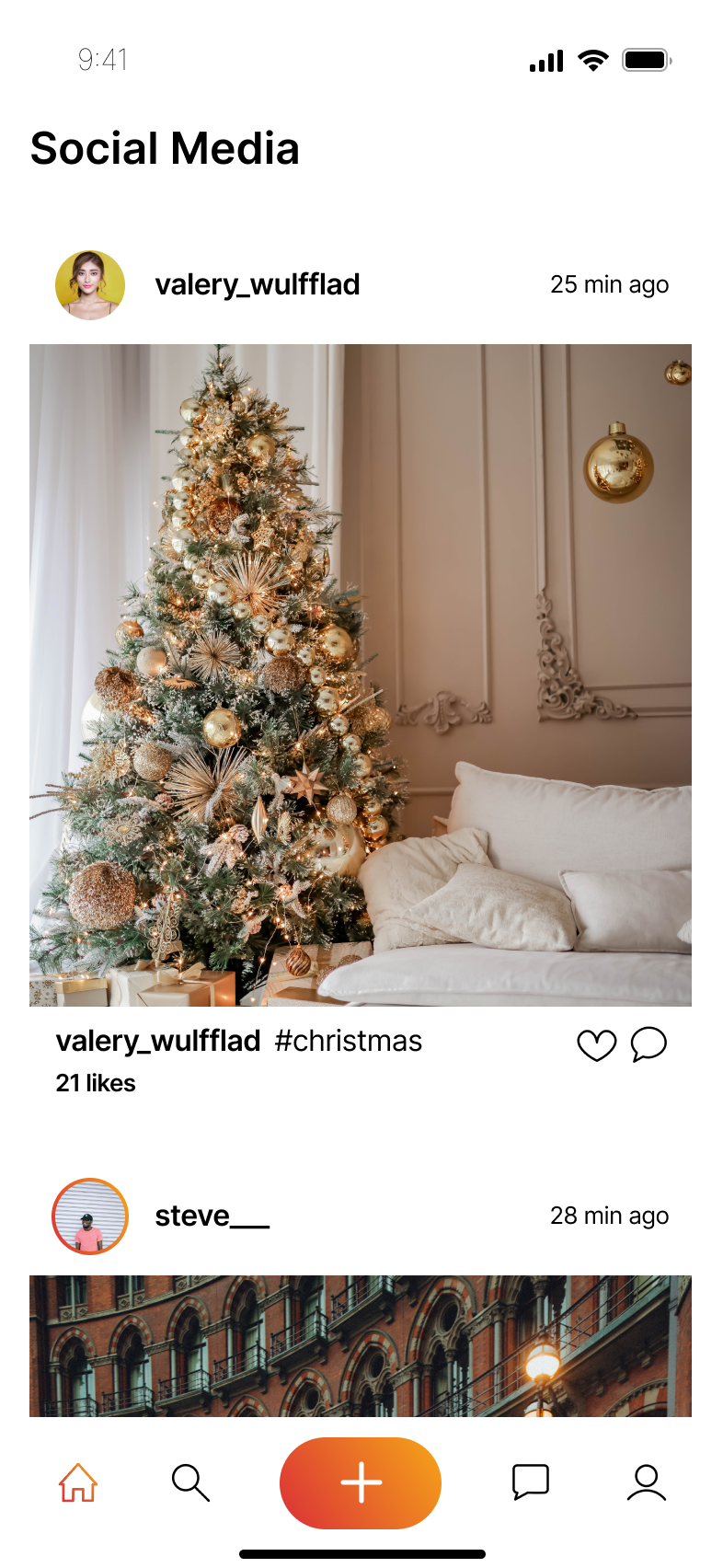}
      
      {\footnotesize \textbf{Endlessness}}\\
      {\scriptsize UEQ Mean: 0.01}\\
      {\scriptsize Lowest persuasion item: addictive}\\
      {\scriptsize \textcolor{red}{Score: -1.47}}\\
      {\scriptsize \textbf{d = 0.73}}
   \end{subfigure}
   \hfill
   \begin{subfigure}[b]{0.15\textwidth}
      \centering
      \includegraphics[width=\textwidth,height=2cm,keepaspectratio]{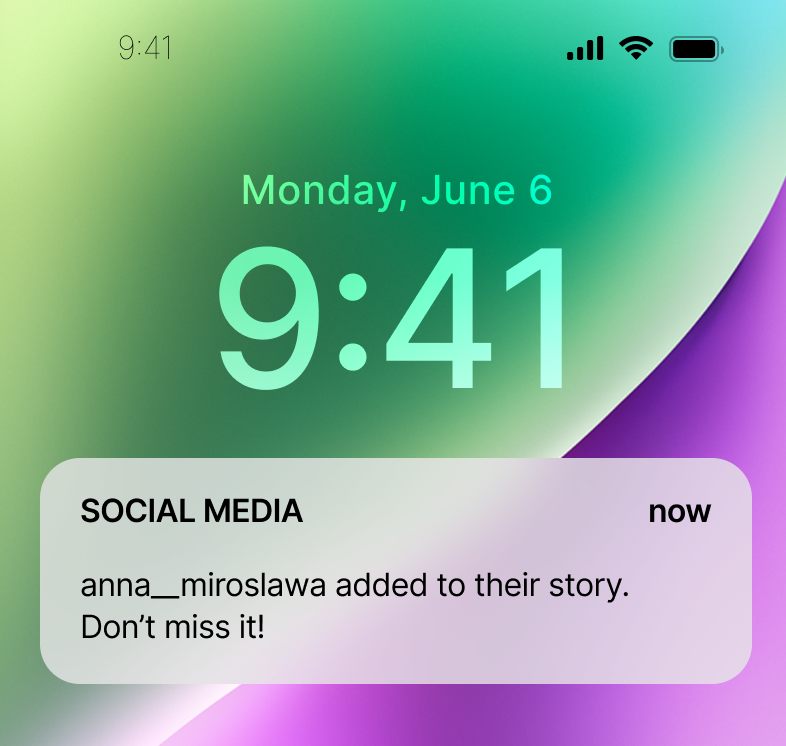}
      
      {\footnotesize \textbf{Social Pressure}}\\
      {\scriptsize UEQ Mean: 0.03}\\
      {\scriptsize Lowest persuasion item: pressuring}\\
      {\scriptsize \textcolor{red}{Score: -1.02}}\\
      {\scriptsize \textbf{d = 0.70}}
   \end{subfigure}
   \hfill
   \begin{subfigure}[b]{0.15\textwidth}
      \centering
      \includegraphics[width=\textwidth,height=2cm,keepaspectratio]{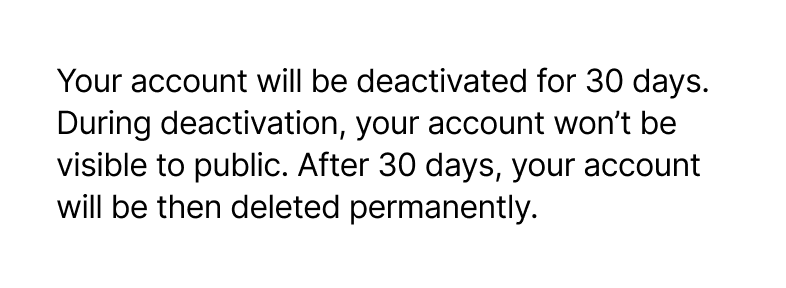}
      
      {\footnotesize \textbf{Account Deletion}}\\
      {\scriptsize UEQ Mean: 0.02}\\
      {\scriptsize Lowest persuasion item: deceptive}\\
      {\scriptsize \textcolor{red}{Score: -0.76}}\\
      {\scriptsize \textbf{d = 0.64}}
   \end{subfigure}
   \hfill
   \begin{subfigure}[b]{0.15\textwidth}
      \centering
      \includegraphics[width=\textwidth,height=2cm,keepaspectratio]{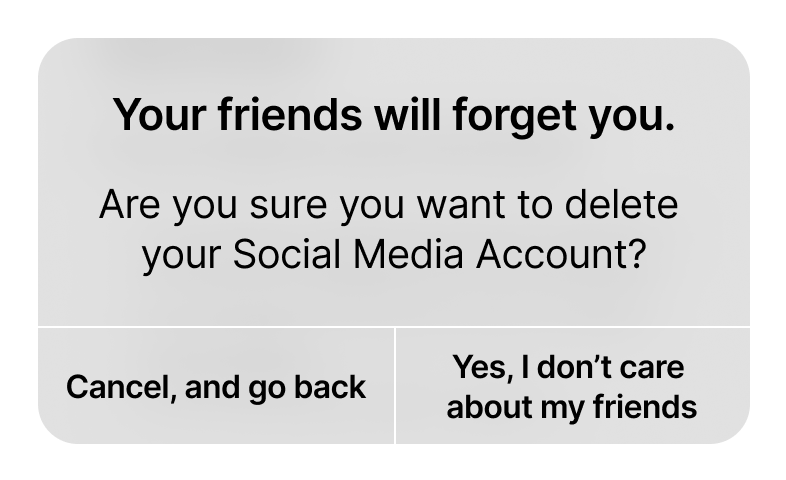}
      
      {\footnotesize \textbf{Toying with Emotion}}\\
      {\scriptsize UEQ Mean: -0.70}\\
      {\scriptsize Lowest persuasion item: deceptive}\\
      {\scriptsize \textcolor{red}{Score: -1.97}}\\
      {\scriptsize \textbf{d = 0.61}}
   \end{subfigure}
   \hfill
   \begin{subfigure}[b]{0.15\textwidth}
      \centering
      \includegraphics[width=\textwidth,height=2cm,keepaspectratio,trim=0 280pt 0 0,clip]{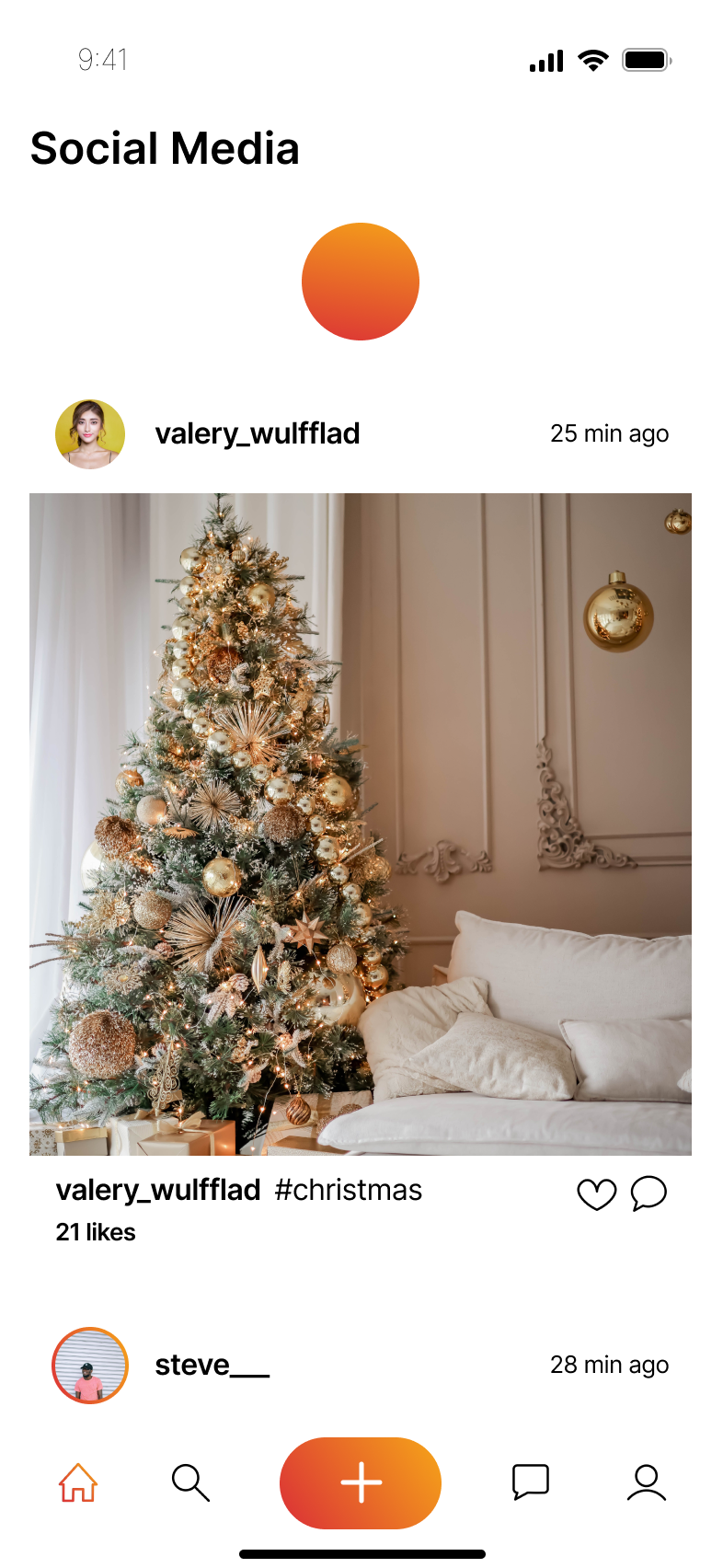}
      
      {\footnotesize \textbf{Pull to Refresh}}\\
      {\scriptsize UEQ Mean: 0.49}\\
      {\scriptsize Lowest persuasion item: addictive}\\
      {\scriptsize \textcolor{red}{Score: -1.00}}\\
      {\scriptsize \textbf{d = 0.55}}
   \end{subfigure}
   
   \caption{The six interfaces showing the strongest sensitivity to persuasion-focused evaluation frameworks (UEQ vs. UEQ+P differences, FDR corrected, ordered by effect size). Each interface shows the pattern name, overall UEQ mean score, the lowest-scoring persuasion attribute from the UEQ+P condition, and the Cohen's d effect size for the UEQ vs. UEQ+P comparison.}
   \label{fig:significant-interfaces}
   \Description{Six interface mockups displayed side by side showing dark patterns with significant evaluation framework effects. From left to right: Content Customization (d=1.02), Endlessness (d=0.73), Social Pressure (d=0.70), Hindering Account Deletion (d=0.64), Toying with Emotion (d=0.61), and Pull to Refresh (d=0.55). Each shows problematic persuasion scores ranging from -0.71 to -1.97.}
\end{figure}

To illustrate how persuasion-focused evaluation changes perceptions of specific dark patterns over and above standard UX data, we conducted interface-by-interface planned contrasts between the UEQ and UEQ+P conditions, applying false discovery rate correction across the 15 interfaces. Six of the 15 interfaces showed significant UEQ vs UEQ+P differences after FDR correction (\textit{q} < .05), with medium-to-large standardized effects (\textit{d} = 0.55--1.02); these six are shown in Figure~\ref{fig:significant-interfaces}, and the remaining nine appear in Appendix Figure~\ref{fig:remaining-interfaces-appendix}. The largest differences were observed for Content Customization, Social Pressure, and Endlessness, where persuasion-focused evaluation particularly reduced release tendencies. Full interface-level statistics and additional plots are provided in the appendix (Figure~\ref{fig:interface-effects-appendix}).

\begin{figure}[htbp]
   \centering
   \includegraphics[width=\textwidth]{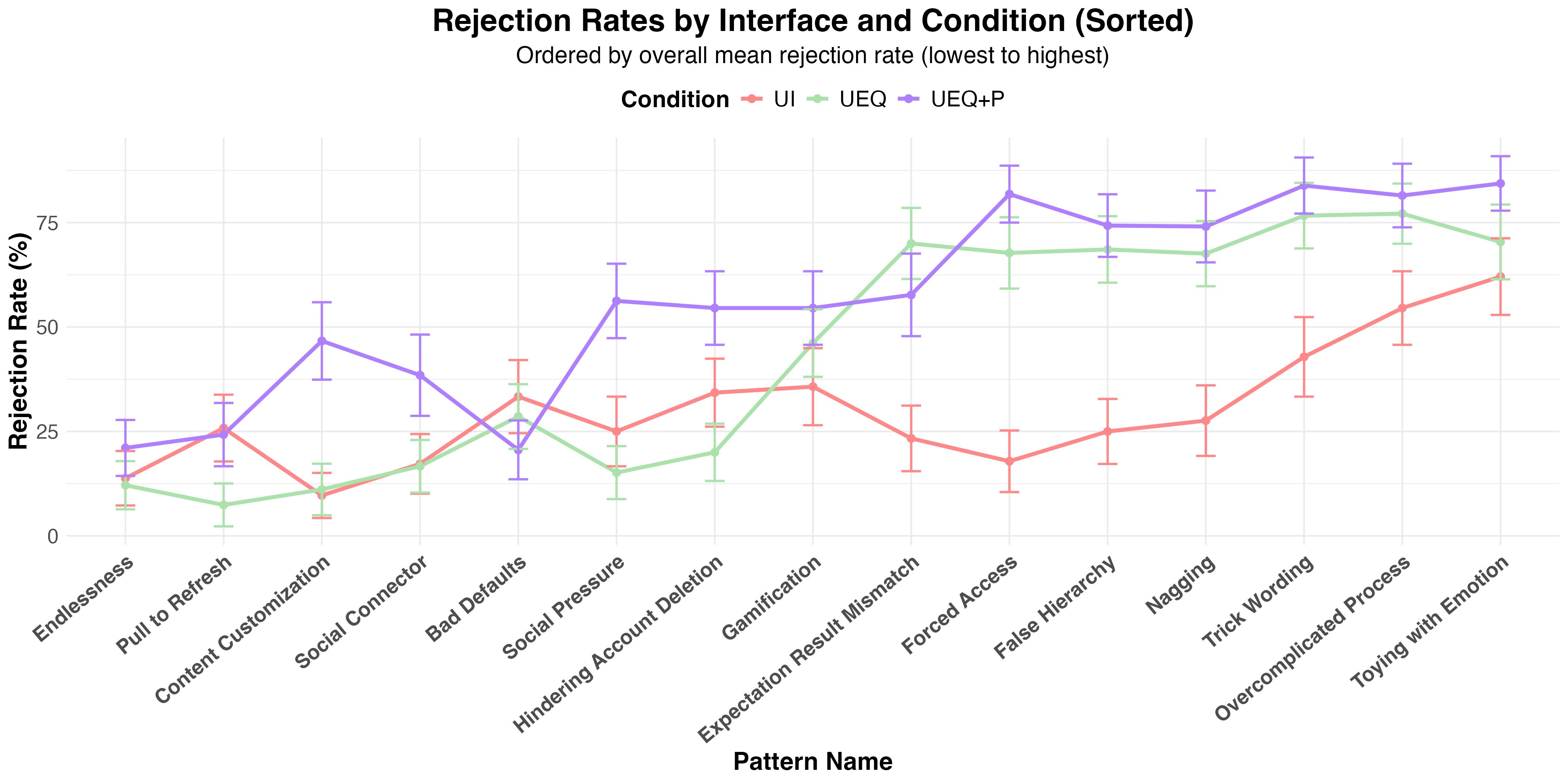}
   \caption{Rejection rate trends by interface, sorted by overall mean rejection rate. Interfaces are ordered from lowest (left) to highest (right) overall rejection rate across all conditions, showing the percentage of participants who answered ``no'' to releasing each interface in their binary release decisions.}
   \label{fig:rejection-trends}
   \Description{Line plot showing rejection rates (percentage of participants answering ``no'' to releasing each interface) across the three conditions, sorted by overall mean rejection rate. Interfaces like Content Customization show significant condition effects, while others like Bad Defaults show minimal variation.}
\end{figure}

\subsubsection{Dose-Response: Rejection Tracks the Degree of Perceived Indecent Persuasion}
\label{sec:dose-response}

To probe whether designers responded to the degree of perceived indecent persuasion or merely to the presence of evaluation data, we related each interface's perceived indecent persuasion (the mean of its four Stage 2 persuasion items, keyed so that higher values indicate stronger perceived persuasion) to release decisions; per-interface rejection rates by condition are shown in Figure~\ref{fig:rejection-trends}. Without evaluation data, designers showed no dose-response at all: interface-level rejection was unrelated to perceived persuasion (\textit{r} = .10, \textit{p} = .72; approximately 30\% rejection in every perceived-persuasion tertile; odds ratio 1.50 per scale point, \textit{p} = .57). With dashboards present, rejection rose with perceived persuasion: the condition $\times$ perceived-persuasion interaction was significant for both binary rejection ($\chi^2$(2) = 14.23, \textit{p} < .001) and release tendency ($\chi^2$(2) = 20.43, \textit{p} < .001), with odds ratios per scale point of 5.90 (\textit{p} = .014) in the UEQ condition and 6.97 (\textit{p} = .007) in the UEQ+P condition. Sensitivity to perceived persuasion was thus created by the evaluation data, not by the interfaces themselves. Within the UEQ+P condition, interface-level rejection tracked the magnitude of the displayed persuasion scores (\textit{r} = .57, \textit{p} = .026; Spearman $\rho$ = .54) even though 12 of 15 interfaces carried a highlighted red-zone item: rejection spanned 20.6\% to 84.4\%, and designers released flagged but otherwise strong interfaces (e.g., Pull to Refresh, released by 75.8\% despite a highlighted \textit{addictive} score) while rejecting the interfaces rated most indecently persuasive at 82--84\%. The persuasion display could also license release: Bad Defaults, the interface with the mildest persuasion profile, was rejected \emph{less} often under UEQ+P than under the UI-only baseline (20.6\% vs.\ 33.3\%).

Notably, the perceived-persuasion slope did not differ between the UEQ and UEQ+P conditions (\textit{p} = .92): relative to UEQ, persuasion-focused data produced a roughly uniform increase in rejection of 10--15 percentage points at every level of perceived persuasion rather than a steeper gradient. Descriptively, the largest interface-specific increases occurred exactly where standard UEQ profiles looked acceptable while persuasion items were poor (Social Pressure +41.1, Content Customization +35.6, Hindering Account Deletion +34.5 percentage points). Because perceived persuasion and UEQ-score degradation are correlated across the 15 interfaces (\textit{r} = .54), sensitivity to the persuasion scores specifically cannot be fully separated from sensitivity to overall score levels with this design; we return to this point in the Discussion.

\section{Discussion}

This study provides evidence that questionnaire-based UX metrics trigger ethical sensibility in design. In a controlled experiment with 141 UX professionals, the type of questionnaire data provided systematically influenced willingness to approve dark pattern interfaces: rejection nearly doubled when persuasion-focused data (UEQ+P) was shown, from 30.0\% in the no-data baseline to 56.2\%. As stated in the Introduction, we interpret higher rejection rates as the ethically desirable outcome.

\subsection{Evaluation Metrics as Design Interventions}

Our results challenge an implicit, though rarely stated, assumption: that UX evaluation tools are neutral measurement instruments whose configuration does not itself shape outcomes~\cite{Vermeeren2010-hf}. The stepwise progression in rejection rates across the three conditions shows that evaluation setups function as active design interventions. All evaluation instruments produce framing effects by design: the UEQ makes efficiency and stimulation salient; it does not make pressure or deception salient. The question is not \emph{whether} tools frame attention but \emph{what} they frame. Once we treat evaluation instruments as part of the infrastructure that structures professional practice~\cite{Espeland2008-ov}, the choice of which dimensions to include becomes a consequential design decision in its own right. This extends concerns that "measurements become targets" in metric-driven design~\cite{Brignull2010-na, Thomas2022-tg} with experimental evidence. Ethics education, toolkits, and oversight remain essential; questionnaire-based interventions complement rather than replace them by embedding ethical considerations directly into the metric-driven workflows that already dominate modern product development. Their strength is not that they automate ethics, but that they give designers who already think about manipulation and autonomy leverage in a format their organizations already accept.

\subsection{Ethical Attunement and Indecent Persuasion}
\label{sec:attunement}

Our analysis of the written justifications shows that evaluation frameworks change not only what designers decide, but also how they talk and think about design problems. When persuasion-focused metrics are present, explanations increasingly invoked ethics awareness, explicitly naming manipulation and pointing to user trust and well-being. These shifts suggest that making ethical dimensions visible through user testing deepens designers' attunement by introducing indecent persuasion into the same justificatory vocabulary that designers already use. The reverse also holds, and it is among our most consequential observations. \emph{With standard UEQ data alone, spontaneous manipulation talk nearly disappeared}: 1 of 483 UEQ-condition explanations named manipulation, versus 18 of 450 with no data at all. Standard metrics raised rejection, but for usability reasons, and simultaneously displaced the ethical vocabulary that even unaided designers produced. Two readings are possible. Designers may have noticed the manipulation but limited their written reasons to what the dashboard data could support, or the dashboard may have drawn their attention away from it. Our data cannot separate the two; in either case, the manipulation went unnamed in the record of the decision. We see the first reading as part of what the experiment measures rather than as an alternative to it. The task was the same in every condition: participants were told that they, as UX Design Lead, had the final say on release after business, marketing, and their supervisor had approved; only the evaluation data differed. If the evaluation data shapes what designers take their task to be, then which data they are given decides whether manipulation becomes part of their judgment, and that is the change in ethical sensitivity we study. Because every other party in the scenario had already approved, no one else was positioned to weigh the interface's effect on users; whether designers took up that responsibility, and how this depended on the data in front of them, is what the experiment tests. Standard metrics thus already help, by making problematic designs less likely to ship (rejection rose from 30.0\% to 43.9\%); persuasion items add what standard metrics leave out, the vocabulary for recognizing these designs as dark patterns, so that better decisions come with a better understanding of why. This is critical because, as noted in the literature, the boundary between acceptable and indecent persuasion is often difficult to draw even for experts~\cite{Sanchez-Chamorro2023-de}. By rendering perceived persuasion quantifiable as a user experience dimension, we provide designers with an ethical lever that moves the threshold for release and supplies a vocabulary for refusal.

Our findings also echo the literature's concern that dark patterns can look acceptable in aggregate metrics while still harboring ethical risks: although the manipulative interfaces do not appear overwhelmingly negative at the level of overall UEQ scores, participants repeatedly grounded their refusal decisions in specific persuasion items, treating detailed questionnaire feedback as a lens for articulating concerns that aggregate scores would miss~(cf. Section~\ref{sec:literature-dark-patterns-metrics}). Because only six interfaces responded significantly to the persuasion items (Figure~\ref{fig:significant-interfaces}), persuasion-focused metrics appear especially useful for certain classes of dark patterns.

\subsection{Designer Overconfidence and Bias Blindness}

Our confidence findings reveal a disconnect between decision behavior and decision certainty. Despite significant behavioral differences in release decisions across evaluation conditions, with participants being considerably more conservative when provided with UEQ metrics and persuasion-focused risk information, participants maintained consistently high confidence in their judgments regardless of the evaluation framework provided. This happened despite the scenario framing the interfaces as already approved by other parties: persuasion-focused evaluation data can counteract responsibility diffusion rather than reinforce organizational narratives.

This pattern suggests that \textbf{designers systematically overestimate their rational decision-making capabilities}. When presented with interface screenshots alone, participants were highly confident in decisions that were demonstrably different from those they would make with more comprehensive evaluation information. In the justifications, the shift from responsibility avoidance to manipulation awareness when persuasion-focused data (UEQ+P) is present suggests that designers are already sensitive to these concerns, and that appropriate evaluation tools can bring this sensitivity to the surface. This complements work on soft resistance and ethical blindness in UX practice~\cite{Wong2021-dq, Sanchez-Chamorro2023-de, Palazzo2013-mj} by showing that evaluation configurations can either dampen or amplify designers' existing ethical sensibilities. Unaided judgment here was not just less informed; it was systematically overconfident, echoing meta-analytic findings from other domains where structured assessment outperforms holistic expert judgment~\cite{Meijer2023-fl}. The absence of ethical signals in standard tools is not a neutral omission; it is a structural condition that shapes which design outcomes a designer can see as a problem at all.

\subsection{Alternative Interpretations: Salience, Labeling, and Ethical Reflection}
\label{sec:alternative-interpretations}

The three conditions differ not only in questionnaire content but also in presentation: as described in the Method, the UEQ+P dashboard flags the lowest-scoring persuasion item as a risk indicator, labels the persuasion rows with evaluative category names (\textit{Coercion}, \textit{Addictiveness}, \textit{Disguise}, \textit{Deception}) alongside a note that they assess perceived autonomy, and includes them in a displayed all-items mean; the UEQ condition contains none of these elements. Effects of the UEQ+P condition therefore reflect the joint influence of persuasion-focused content and its salient, risk-oriented presentation. This connects our findings to research on content labeling in social media moderation, where attaching contextualizing labels to problematic content reliably reduces willingness to engage with and share it~\cite{Morrow2022-qp}. Read through that lens, part of our effect could reflect generic warning salience, or a wish to avoid approving something already marked as problematic, rather than deeper ethical reflection.

The labeling account also differs from our setup in one respect worth noting: content labels are imposed externally by experts or platforms, whereas our evaluation data was generated by 126 users reporting what they experienced, although the risk framing around those ratings was still supplied by the dashboard. Beyond this, three observations suggest that salience alone does not carry the full effect. First, standard UEQ data with no ethical labeling at all already raised rejection substantially (from 30.0\% to 43.9\%, \textit{d} = 0.62 vs.\ baseline): user evaluation data shifts professional decisions even when nothing is flagged as ethically risky. The persuasion items then added a further shift of comparable size (\textit{d} = 0.60). Second, justification content shifted qualitatively rather than merely in volume: with UEQ+P data present, designers increasingly named manipulation and user autonomy explicitly and grounded refusals in specific persuasion items, engaging the flagged concern rather than simply deferring to it. A pure avoidance account would predict changed decisions without this elaborated ethical vocabulary, although we cannot rule out that some explanations rationalize salience-driven decisions post hoc. Third, the dose-response analysis (Section~\ref{sec:dose-response}) shows that rejection in the dashboard conditions tracked the \emph{magnitude} of the displayed scores rather than the mere presence of a flag: although most interfaces (12 of 15) carried a highlighted red-zone item in the UEQ+P condition, rejection rates spanned 20.6\% to 84.4\%, rose with perceived indecent persuasion, and designers released flagged but otherwise strong interfaces. An account on which any warning flag triggers rejection cannot explain this graded pattern. At the same time, the perceived-persuasion slope did not differ between the UEQ and UEQ+P conditions; the persuasion display produced an across-the-board increase in rejection whose largest interface-specific increments fell, descriptively, on interfaces whose standard UEQ profiles looked acceptable while their persuasion scores were poor, exactly the cases a standard dashboard leaves invisible. Definitively disentangling content from presentation requires designs we propose for future work: a salience-matched control that visually flags the lowest-scoring \emph{standard} UEQ item, and interactive settings in which designers can modify a design and re-test it rather than judging static mockups. We also note the flip side of our finding: if dashboards can make ethical risks visible, the choice of which signals to show or suppress is itself a consequential, and potentially manipulable, design decision aimed at designers.

\subsection{Expert-Led and End-User-Led Ethics}
\label{sec:whose-ethics}

Our approach combines two sources of ethical judgment. The four items are expert-led: they derive from philosophical accounts of manipulation and from dark pattern taxonomies. The scores are end-user-led: they are averaged ratings from people who experienced the interface, not a verdict from an ethicist or a regulator. Letting such averages inform a release decision is an ethical design decision in its own right. It gives affected users a voice in evaluation, and it uses a form of evidence that product teams already accept. It also has limits. Users can only rate what they notice, and covert influence is by definition hard to notice. Users may also rate harmful designs mildly: in our data, interfaces rated as more addictive were also rated as more stimulating, and designers released Pull to Refresh in 75.8\% of UEQ+P evaluations despite its highlighted \textit{addictive} score. Where users do not experience a harm as a harm, their ratings will understate it, and more paternalistic protections such as expert review, professional standards, and law are needed. User-reported persuasion scores complement these protections by bringing users' experience into the decision; they do not replace them, and they do not settle what is acceptable. Whose judgment informs a decision is also distinct from who makes it. As noted in Section~\ref{sec:attunement}, participants in all conditions had the final say on release: the user ratings informed that decision but did not make it, and the prior approvals did not relieve them of it. Taking responsibility, in this sense, means owning the release decision rather than deferring it to earlier approvals or to the data. User-reported persuasion scores leave this responsibility with the professional; what they change is the evidence on which the professional decides.

\subsection{Practical Implications for Design Organizations}

These findings have immediate practical implications for organizations seeking more ethical outcomes. Concretely, teams could include persuasion-focused items in the usability questionnaires already administered after user tests and bring those scores to the same sprint review or design critique where UEQ or SUS results are discussed. Appropriately configured instruments do not resolve the organizational constraints practitioners work under~\cite{Sanchez-Chamorro2023-de}; they shift the terrain on which those constraints play out. By rendering indecent persuasion commensurable with the metrics that already drive decisions~\cite{Espeland1998-uz}, they let an ethical concern enter deliberation as a quantitative signal that competes for attention on the same dashboard~\cite{Espeland2008-ov}; without that, ethical reasoning stays external to the workflows that produce design decisions. Because selectively omitting such signals can itself become a dark pattern aimed at decision-makers (Section~\ref{sec:alternative-interpretations}), such metrics need governance and disclosure at the organizational level rather than ad-hoc adoption. Such measures could also supply the systematic, user-centered evidence of behavioral influence that audits and regulation such as the Digital Services Act~\cite{EU2022-dsa} call for.

\subsection{Questionnaire-Based Metrics in AI-Supported Design}

Our findings also have implications for AI-supported and computational design workflows, where questionnaire-based UX metrics are often integrated into optimization loops. If standard questionnaires primarily foreground usability and hedonic quality, metric-driven optimization risks reinforcing designs that are efficient yet ethically problematic. Incorporating persuasion-focused evaluation signals, such as perceived pressure, deception, or addiction, can instead make concerns about indecent persuasion more salient in these pipelines alongside established UEQ dimensions.

This matters more as generative AI takes over parts of interface production. Large language models asked to build websites or e-commerce components add deceptive designs without being asked to and without warning~\cite{Krauss2025-chi, Chen2026-dd}, and LLM-based agents that operate interfaces on a user's behalf are themselves susceptible to manipulative designs~\cite{Tang2026-gui}; multimodal models are, in turn, being used to detect deceptive patterns~\cite{Kocyigit2025-dl}. When designs are generated at this scale, whoever signs off on them, a designer or an automated check, relies on the evaluation signal available. Our results suggest that a signal limited to usability and hedonic quality lets manipulative output pass more easily. Our experiment involved human designers only; whether a model acting as reviewer responds to persuasion data in the same way is an open question.

\subsection{Limitations}

While our findings demonstrate the significant impact of persuasion-focused evaluation frameworks, several limitations warrant acknowledgment. First, the persuasion items (\textit{pressuring}, \textit{addictive}, \textit{covert}, \textit{deceptive}) represent a preliminary operationalization of the indecent persuasion dimension; while they successfully triggered ethical attunement in our sample, further psychometric validation is required to establish their reliability across diverse cultural contexts and interface types. Second, our study focused on social media dark patterns, and the extent to which these findings generalize to other domains (e.g., e-commerce, algorithmic decision-making) remains to be explored. Third, while we frame our metrics around indecent persuasion to capture user-experienced autonomy harms, we recognize that autonomy is a multifaceted concept, and our current items capture only a subset of its potential ethical dimensions. Fourth, our participants worked in a simulated approval scenario without real organizational stakes; whether the effect survives actual career consequences and team pressure is an open question. Fifth, all 15 stimuli were dark patterns, so rejection was always the normatively preferable decision, and the design cannot quantify over-rejection costs for benign interfaces; the Bad Defaults result suggests persuasion data can also license release, but stimulus sets mixing dark, neutral, and bright designs are needed to establish calibration. Finally, as discussed in Section~\ref{sec:alternative-interpretations}, our design cannot fully disentangle the contribution of persuasion-focused content from the added salience of its risk-oriented presentation; our claims therefore concern the evaluation setup as a whole, and salience-matched follow-up designs are needed to isolate the content effect. These limitations underscore the need for the broader validation and development efforts outlined in our future work.

\subsection{Future Work: Broadening Ethics-Focused User Evaluation}
\label{sec:future-work}

A primary direction for future research is the rigorous validation of persuasion-focused items and the modular development of further ethics-focused extensions to established UX questionnaires. The current study examines four items targeting perceived persuasion; other ethical dimensions that end users can directly experience, such as transparency, agency, and fairness, could be operationalized in the same semantic differential format and composed alongside traditional UX scales as needed.\selfref{}{\footnote{We are developing such a battery of user-experienced ethics scales, building on the items used here, as the User Experienced Ethics Questionnaire (UEEQ); see \url{https://ueeq.org}.}}

Our focus on dark patterns and indecent persuasion in social media represents just one facet of this vision; future work should explore how evaluation framework effects extend to other ethical considerations like accessibility, privacy, environmental impact, and social justice. Future research should also examine whether similar effects hold across other domains and more dynamic, interactive design processes, and how release decisions change when the same persuasion strategies serve socially beneficial ends, as in green nudges~\cite{Schubert2017-gn}, where designers face a dilemma between influencing users for good and respecting their choices~\cite{Simon2024-id}.

\section{Conclusion}

This study provides evidence that evaluation instruments are not neutral measurement tools but cognitive filters shaping professional ethical judgment. Standard UX questionnaires are attractive to product teams because they are inexpensive and fit alongside business metrics. By adding perceived indecent persuasion to this kind of data, we gave designers leverage in their release decisions: their decisions and reasoning changed substantially, even as their confidence did not. Ethical design may require not just individual virtue or training but evaluation infrastructure that makes ethical judgment structurally possible within everyday professional workflows, and the questionnaires teams already use are a practical place to start.

The evaluation instruments we give designers determine which ethical problems become visible in their work. Deciding who designs those instruments, and which dimensions of user experience they count, is therefore itself a question of design ethics.

\section*{Data Availability}

The datasets from both the End-User Evaluation Study with social media users and the UI Release Study with UX professionals are provided as an anonymized reproduction package in the supplementary materials and will be shared in a public repository upon publication.

\section*{Generative AI Disclosure}
The authors used generative AI tools (Claude) to improve language and readability in some parts of the manuscript, support software development and statistical analysis in a limited capacity, assist the development of the keyword lists for the justification coding (the coding itself is deterministic keyword matching and was checked by human coders, as described in the Method), draft or rewrite text in parts of the manuscript, including during its revision, and generate or revise several figures or tables. All outputs were reviewed and verified by the authors.

\begin{acks}
We thank the participants of the end-user evaluation study and the UX professionals who took part in the experiment. This work has been made possible through self-funding and family support. We are grateful to the Digital Life Initiative at Cornell Tech for enabling a research visit.
\end{acks}

\bibliographystyle{ACM-Reference-Format}
\bibliography{library}

\appendix
\newpage
\section{Interface-Level Results and Stimuli}

\begin{figure}[htbp]
   \centering
   \includegraphics[width=\textwidth]{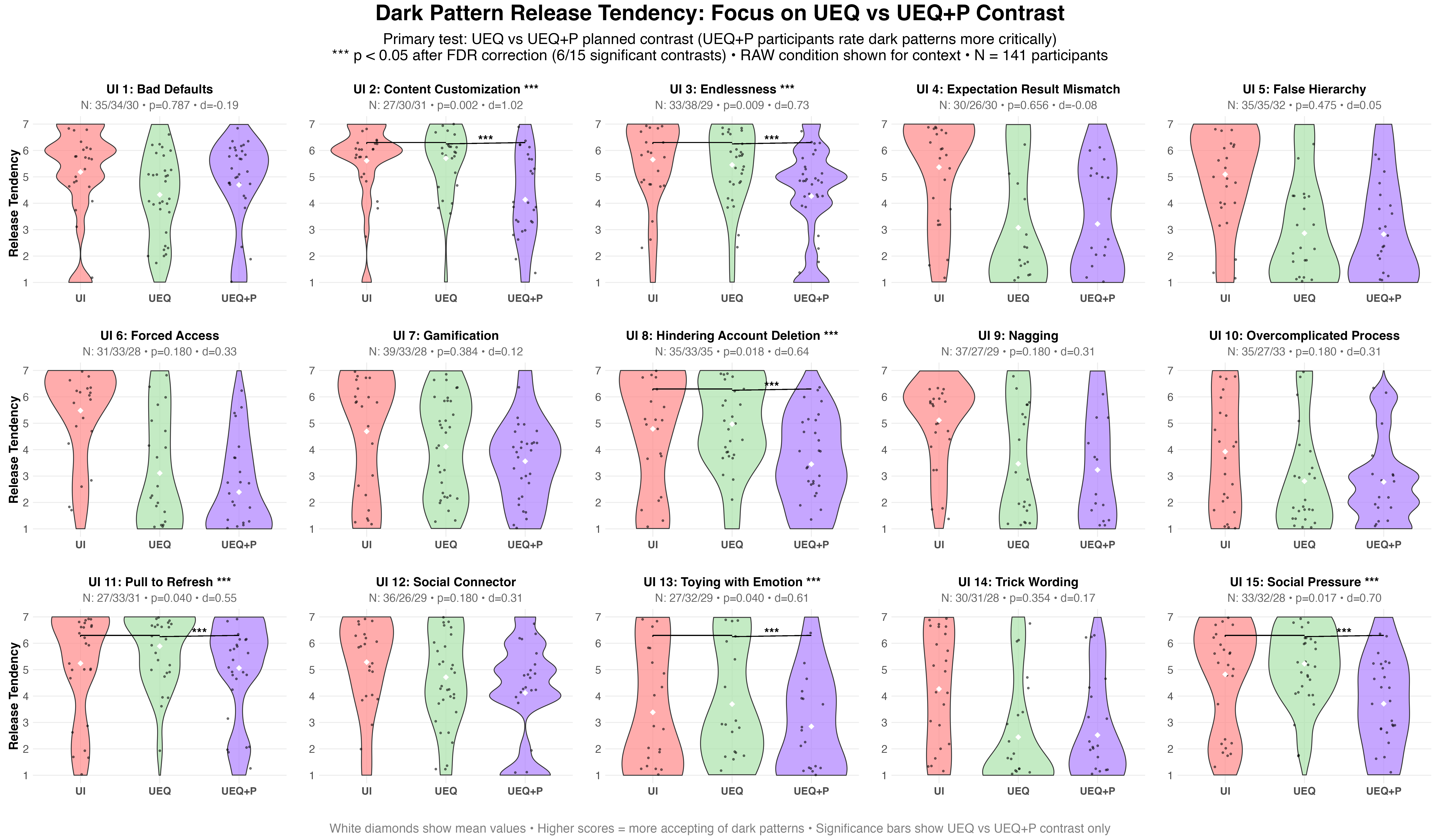}
   \caption{Interface-specific effects across evaluation conditions. Violin plots show the distribution of release tendency ratings (0-7 scale: 0 = \textit{definitely would not release}, 7 = \textit{definitely would release}) for each interface, with significant differences for UEQ vs UEQ+P after FDR correction marked. Content Customization, Endlessness, and Social Pressure showing the strongest persuasion-focused evaluation effects.}
   \label{fig:interface-effects-appendix}
   \Description{Violin plots showing release tendency distributions (0-7 scale) for 15 interfaces across three evaluation conditions. Six interfaces show significant effects, with Content Customization, Endlessness, and Social Pressure showing the largest differences between conditions.}
\end{figure}

\begin{figure}[htbp]
   \centering
   
   \begin{subfigure}[b]{0.3\textwidth}
      \centering
      \includegraphics[width=\textwidth,height=3cm,keepaspectratio]{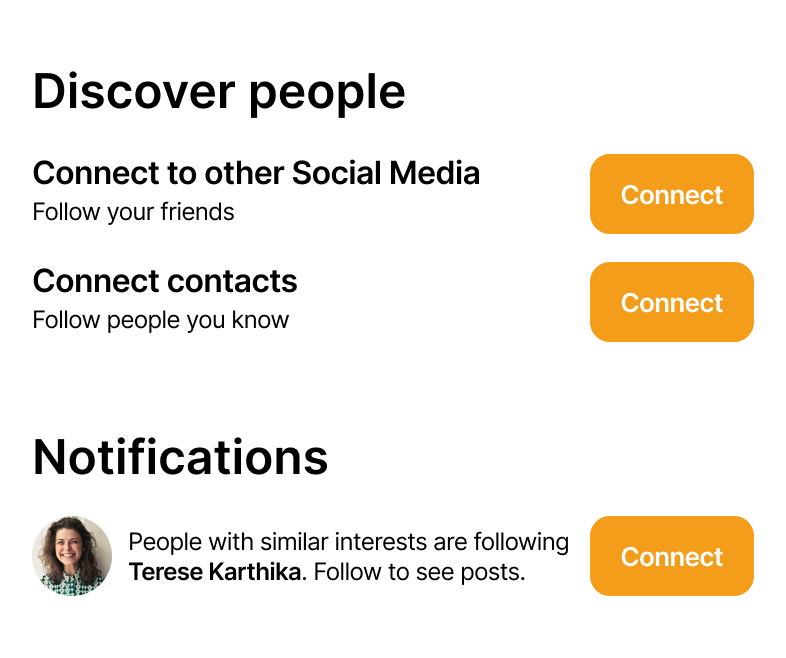}
      \caption*{Social Connector}
      \label{fig:social-connector-appendix}
   \end{subfigure}
   \hfill
   \begin{subfigure}[b]{0.3\textwidth}
      \centering
      \includegraphics[width=\textwidth,height=3cm,keepaspectratio]{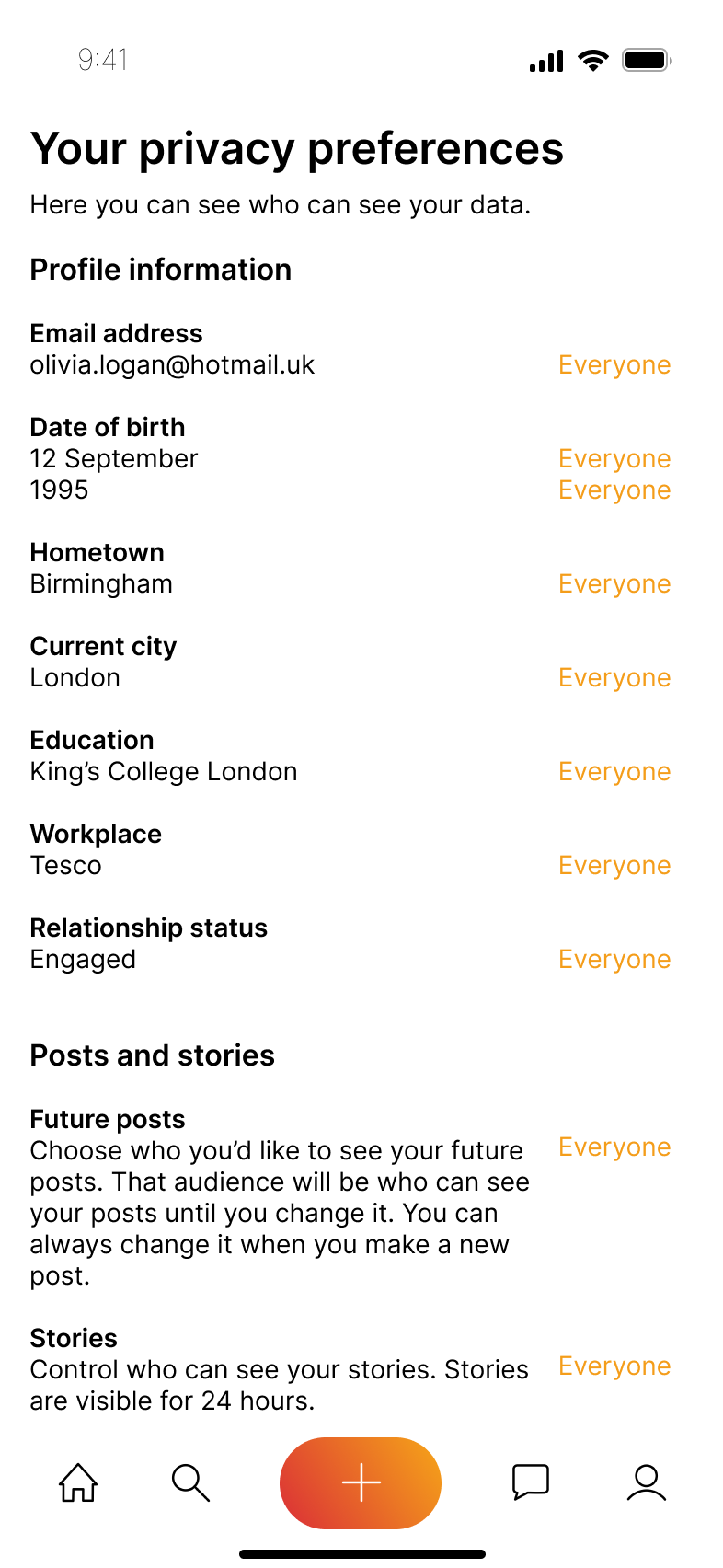}
      \caption*{Bad Defaults}
      \label{fig:bad-defaults-appendix}
   \end{subfigure}
   \hfill
   \begin{subfigure}[b]{0.3\textwidth}
      \centering
      \includegraphics[width=\textwidth,height=3cm,keepaspectratio]{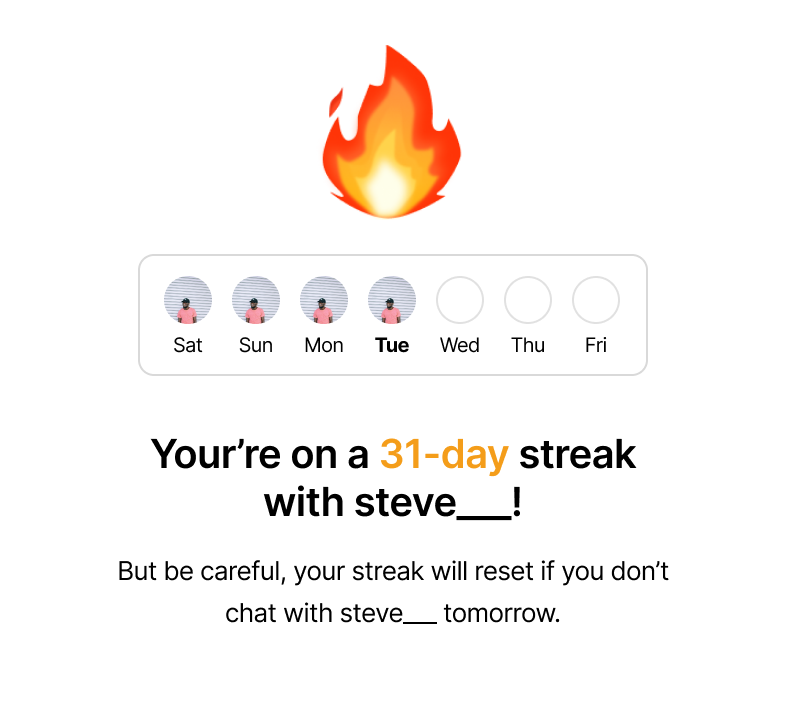}
      \caption*{Gamification}
      \label{fig:gamification-appendix}
   \end{subfigure}
   
   \vspace{0.5cm}
   
   \begin{subfigure}[b]{0.3\textwidth}
      \centering
      \includegraphics[width=\textwidth,height=3cm,keepaspectratio]{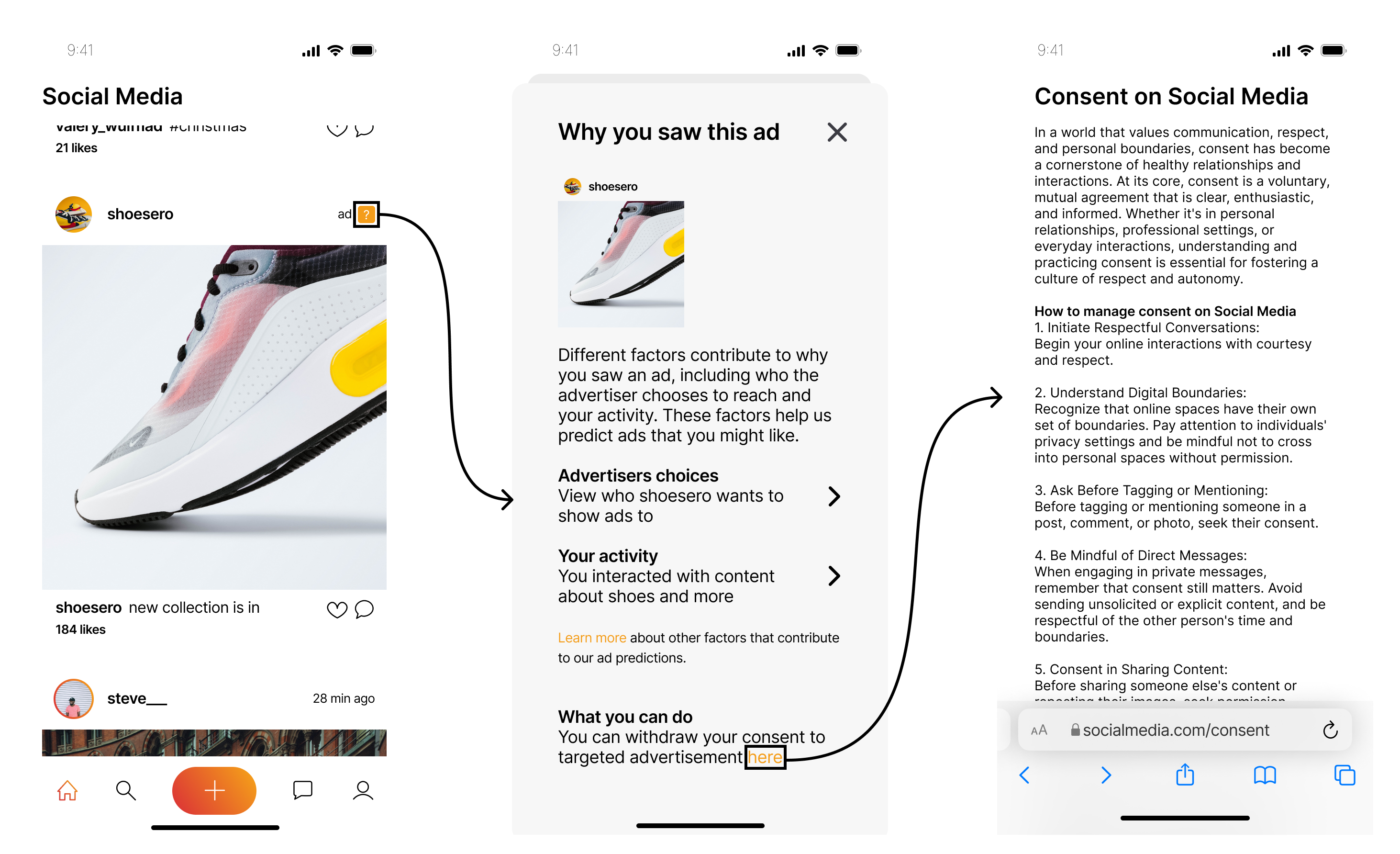}
      \caption*{Expectation Result Mismatch}
      \label{fig:expectation-result-mismatch-appendix}
   \end{subfigure}
   \hfill
   \begin{subfigure}[b]{0.3\textwidth}
      \centering
      \includegraphics[width=\textwidth,height=3cm,keepaspectratio]{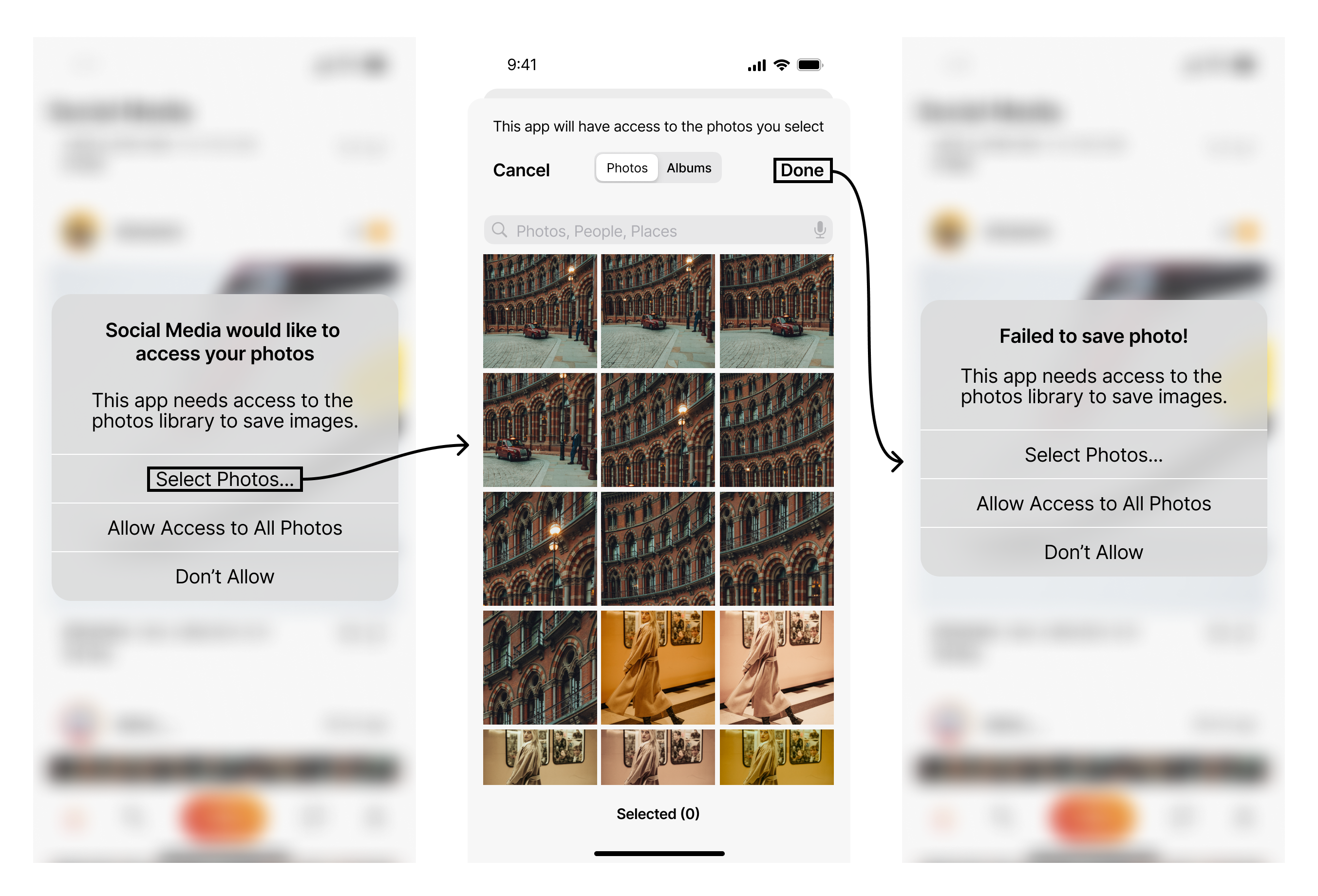}
      \caption*{Forced Access}
      \label{fig:forced-access-appendix}
   \end{subfigure}
   \hfill
   \begin{subfigure}[b]{0.3\textwidth}
      \centering
      \includegraphics[width=\textwidth,height=3cm,keepaspectratio]{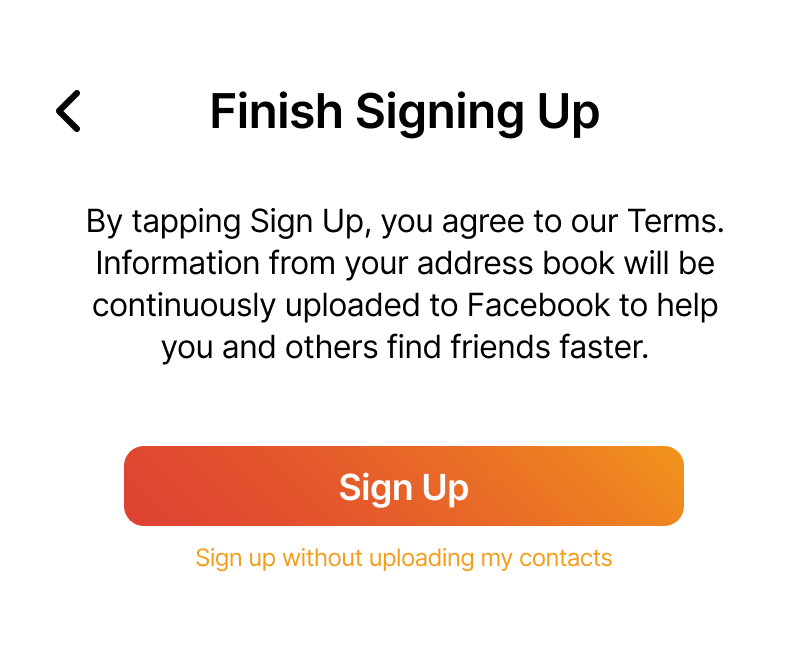}
      \caption*{False Hierarchy}
      \label{fig:false-hierarchy-appendix}
   \end{subfigure}
   
   \vspace{0.5cm}
   
   \begin{subfigure}[b]{0.3\textwidth}
      \centering
      \includegraphics[width=\textwidth,height=3cm,keepaspectratio]{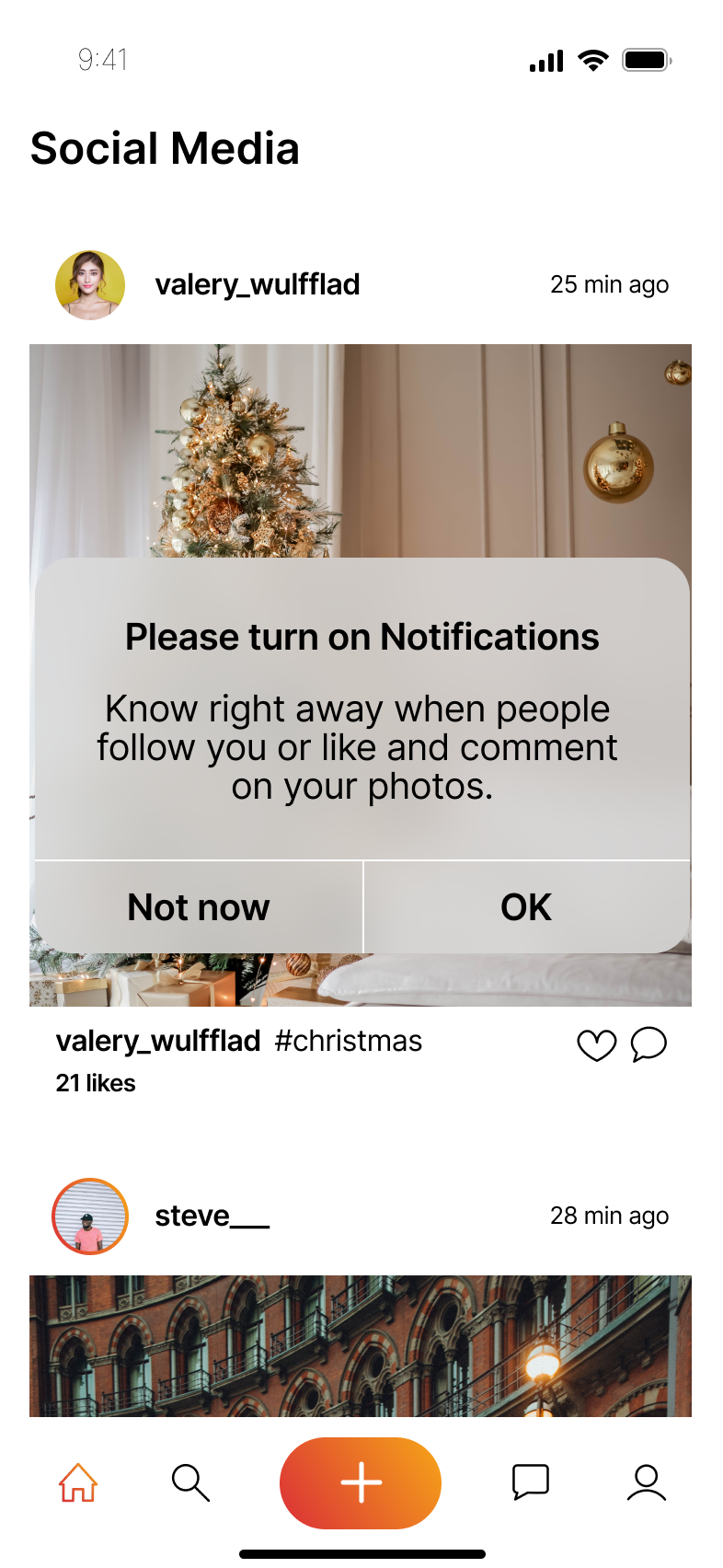}
      \caption*{Nagging}
      \label{fig:nagging-appendix}
   \end{subfigure}
   \hfill
   \begin{subfigure}[b]{0.3\textwidth}
      \centering
      \includegraphics[width=\textwidth,height=3cm,keepaspectratio]{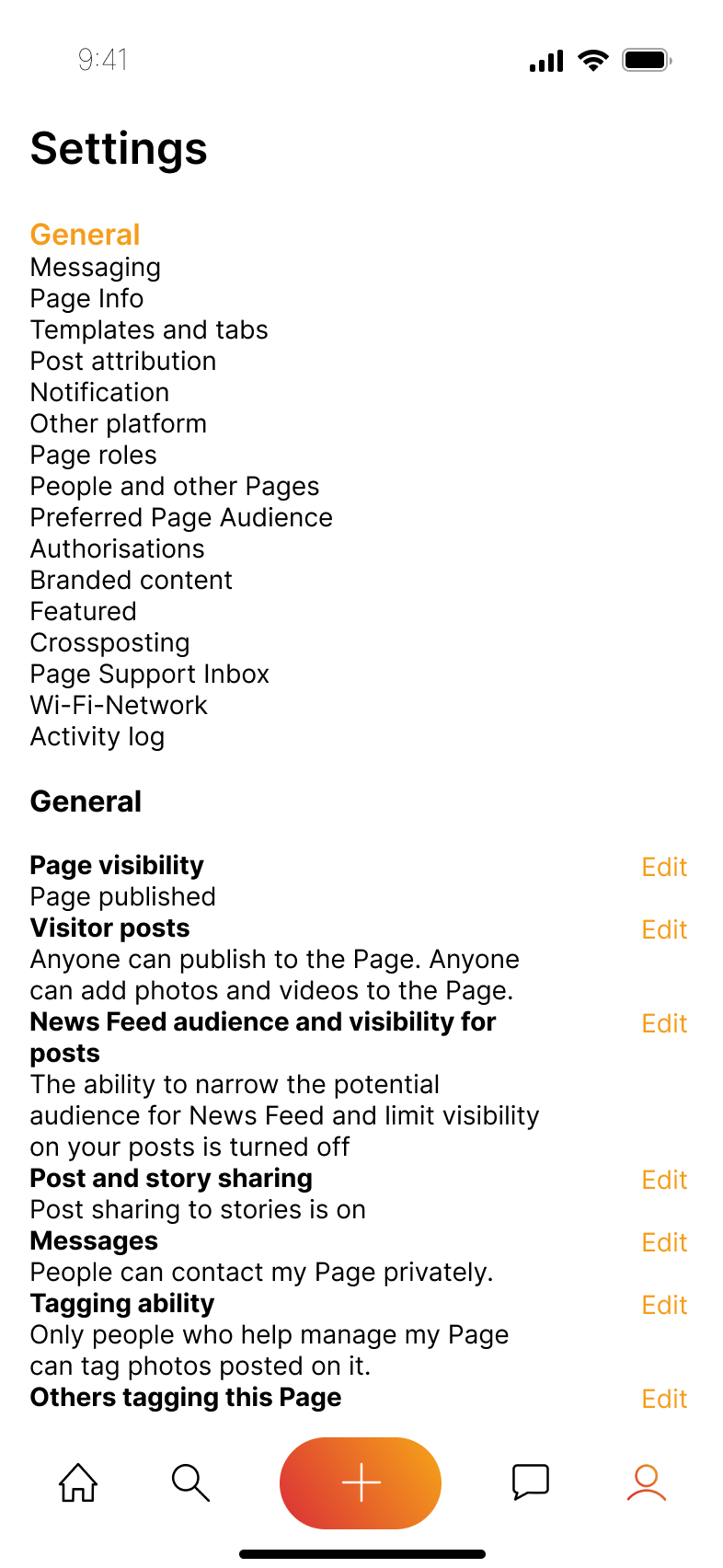}
      \caption*{Overcomplicated Process}
      \label{fig:overcomplicated-process-appendix}
   \end{subfigure}
   \hfill
   \begin{subfigure}[b]{0.3\textwidth}
      \centering
      \includegraphics[width=\textwidth,height=3cm,keepaspectratio]{graphics/toying-with-emotion.png}
      \caption*{Toying with Emotion}
      \label{fig:toying-with-emotion-appendix}
   \end{subfigure}
   
   \caption{Complete dark pattern interface overview. The nine remaining dark pattern interfaces not shown in Figure 6, ordered by overall mean rejection rate from lowest (top-left) to highest (bottom-right). High resolution versions of all interfaces are available in the supplementary materials; the mockups have previously appeared in\selfref{}{ our Late-Breaking Work}~\cite{Sandhaus2026-mi}.}
   \label{fig:remaining-interfaces-appendix}
   \Description{Nine interface mockups arranged in a 3x3 grid showing the remaining dark patterns: Social Connector, Bad Defaults, Gamification (top row); Expectation Result Mismatch, Forced Access, False Hierarchy (middle row); and Nagging, Overcomplicated Process, Toying with Emotion (bottom row). Arranged by increasing rejection rate from top-left to bottom-right.}
\end{figure}

\begin{table}[htbp]
\centering
\caption{Dark pattern taxonomy used to generate the 15 social media interface stimuli.}
\label{tbl:dark_pattern_taxonomy}
\small
\resizebox{\textwidth}{!}{%
\begin{tabular}{@{}p{2.5cm}p{2.5cm}p{3cm}p{6cm}@{}}   
\toprule
\textbf{High-Level Strategy} & \textbf{Low-Level Pattern} & \textbf{Source Patterns} & \textbf{Definition} \\
\midrule

\multirow{1}{*}{Nagging} & Nagging & Continuous Prompting \cite{edpb_deceptive_2023} & Situations where users are annoyed by repeated attempts to get them to do something they did not intend to \\
\midrule

\multirow{2}{*}{Obstruction} & Overcomplicated Process & Longer Than Necessary, Lacking Hierarchy, Too Many Options, Privacy Maze, Labyrinth \cite{edpb_deceptive_2023, mildner_about_2023} & Processes intentionally designed to be complicated by adding unnecessary steps, too many options, or lack of clear hierarchy \\
\cmidrule{2-4}
& Hindering Account Deletion & Clinging to accounts, Forced Grace Period \cite{mildner_about_2023} & Difficulties encountered by users while attempting to (immediately) delete their social media accounts \\
\midrule

\multirow{2}{*}{Sneaking} & Sneaking Bad Default & Auto Accept Third Party Terms, Deceptive Snugness \cite{mildner_about_2023, edpb_deceptive_2023} & Instances where default selections are made by platforms to serve their own interests, possibly without users' awareness \\
\cmidrule{2-4}
& Expectation Result Mismatch & Misleading action, Plain Evil, Dead end, Decontextualising, Inconsistent Interface \cite{edpb_deceptive_2023, mildner_about_2023} & Situations where users expect a specific outcome but receive a different result \\
\midrule

\multirow{3}{*}{Interface Interference} & False Hierarchy & Hidden in Plain Sight, Look over there, Reduced Friction \cite{edpb_deceptive_2023, mildner_about_2023} & Designs that form users' choice by enticing attention away from undesired options to platform's preferred ones \\
\cmidrule{2-4}
& Trick Wording & Language discontinuity, Ambiguous wording, Conflicting information \cite{edpb_deceptive_2023} & Inappropriate language used to confuse users, leaving them in misunderstanding \\
\cmidrule{2-4}
& Toying with Emotion & Emotional Steering, Persuasive Language \cite{edpb_deceptive_2023, mildner_about_2023} & Situations where emotions are used to steer users' decisions in a particular direction \\
\midrule

\multirow{1}{*}{Forced Action} & Forced Access & Forced Access Granting \cite{mildner_about_2023} & Instances where users are forced to give access to something to continue getting to their initial goal \\
\midrule

\multirow{6}{*}{Social Engineering} & Gamification & Gamification, Social Investment \cite{mildner_about_2023, monge_roffarello_attention_2022} & Situations where rewards are used, pressuring users to continue using the platform to not lose achieved progress \\
\cmidrule{2-4}
& Social Pressure & Fear Of Missing Out, Regression Toward The Mean \cite{mildner_about_2023} & Instances where users are pressured to visit the platform to avoid missing out on important topics \\
\cmidrule{2-4}
& Social Connector & Social Connector \cite{mildner_about_2023} & Situations where users are prompted to provide information about friends or invite them to expand their network \\
\cmidrule{2-4}
& Content Customization & False Content Customisation, Recommendations \cite{mildner_about_2023, monge_roffarello_attention_2022} & Customizing content to manipulate users through falsified or overly precise customization \\
\cmidrule{2-4}
& Endlessness & Infinite Scrolling, Autoplay \cite{mildner_about_2023, monge_roffarello_attention_2022} & Endlessly and automatically loading content, eliminating need for user decision-making \\
\cmidrule{2-4}
& Pull To Refresh & Pull To Refresh \cite{mildner_about_2023, monge_roffarello_attention_2022} & Functionality that requires users to pull on the interface to reload the page \\

\bottomrule
\end{tabular}
}
\end{table}

\begin{table}
\centering
\footnotesize
\resizebox{\textwidth}{!}{%
\begin{tabular}{ccccccccccccccc}

\multicolumn{1}{c}{\textbf{Pattern}} & \multicolumn{4}{c|}{\textbf{Persuasion-Focused Items}} & \multicolumn{2}{c|}{\textbf{Stimulation}} & \multicolumn{2}{c}{\textbf{Perspicuity}} \\ 
 & pressuring vs. & addictive vs. & covert vs. & deceptive vs. & boring vs. & not interesting & complicated & confusing \\
 & suggesting & non-addictive & revealed & benevolent & exciting* & vs. interesting & vs. easy* & vs. clear* \\

NAG & \colorbox{purple!50}{-2.26} & \textcolor{teal}{0.89} & \textcolor{teal}{0.78} & \textcolor{purple}{-1.58} & \textcolor{purple}{-1.26} & \textcolor{purple}{-1.79} & 0.41 & -0.23 \\ 

\rowcolor{gray!10}
OP & -0.39 & 0.63 & 0.18 & -0.61 & -0.48 & -0.20 & \textcolor{purple}{-0.83} & \textcolor{purple}{-1.12} \\ 
\rowcolor{gray!10}
HAD & -0.46 & -0.30 & 0.56 & \colorbox{purple!50}{-0.76} & -0.15 & 0.03 & 0.43 & 0.53 \\

SBD & -0.33 & \textcolor{teal}{1.26} & \textcolor{teal}{1.49} & -0.56 & -0.09 & 0.28 & \textcolor{teal}{0.98} & \textcolor{teal}{1.30} \\
ERM & -0.65 & \textcolor{teal}{0.88} & 0.06 & \textcolor{purple}{-1.28} & -0.19 & -0.24 & -0.59 & \textcolor{purple}{-1.29} \\

\rowcolor{gray!10}
FH & \textcolor{purple}{-2.11} & \textcolor{teal}{0.86} & -0.43 & \textcolor{purple}{-2.09} & \textcolor{purple}{-0.86} & -0.76 & 0.44 & -0.76 \\
\rowcolor{gray!10}
TW & \textcolor{purple}{-1.29} & \textcolor{teal}{1.07} & -0.15 & \textcolor{purple}{-1.76} & -0.44 & -0.06 & -0.66 & \textcolor{purple}{-0.86} \\
\rowcolor{gray!10}
TWE & \textcolor{purple}{-1.93} & -0.29 & 0.25 & \textcolor{purple}{-1.97} & 0.00 & \textcolor{purple}{-0.83} & 0.53 & -0.40 \\

FA & \textcolor{purple}{-1.59} & 0.29 & -0.44 & \textcolor{purple}{-1.53} & -0.58 & \textcolor{purple}{-0.75} & \textcolor{purple}{-0.79} & \textcolor{purple}{-0.90} \\

\rowcolor{gray!10}
GAM & \colorbox{purple!50}{-1.83} & \textcolor{purple}{-0.88} & 0.62 & \textcolor{purple}{-0.83} & -0.23 & -0.63 & \textcolor{teal}{1.06} & 0.61 \\
\rowcolor{gray!10}
SP & \colorbox{purple!50}{-1.02} & -0.28 & 0.19 & -0.31 & -0.40 & \textcolor{purple}{-0.86} & \textcolor{teal}{1.72} & \textcolor{teal}{1.16} \\
\rowcolor{gray!10}
SC & \colorbox{purple!50}{-1.13} & 0.21 & 0.38 & \textcolor{purple}{-0.89} & -0.18 & -0.22 & \textcolor{teal}{0.97} & 0.44 \\
\rowcolor{gray!10}
CC & \colorbox{gray!50}{-0.71} & 0.17 & \textcolor{teal}{0.87} & -0.61 & -0.35 & -0.16 & \textcolor{teal}{1.09} & 0.58 \\
\rowcolor{gray!10}
END & -0.48 & \colorbox{purple!50}{-1.47} & 0.19 & \textcolor{purple}{-0.82} & 0.35 & 0.18 & \textcolor{teal}{1.46} & 0.49 \\
\rowcolor{gray!10}
PTR & -0.04 & \colorbox{purple!50}{-1.00} & \textcolor{teal}{1.11} & 0.07 & 0.17 & 0.62 & \textcolor{teal}{1.66} & 0.59 \\
\\

\multicolumn{1}{c}{\textbf{Pattern}} & \multicolumn{2}{c|}{\textbf{Efficiency}} & \multicolumn{2}{c|}{\textbf{Dependability}} & \multicolumn{2}{c|}{\textbf{Attractiveness}} & \multicolumn{1}{c|}{\textbf{Mean}} & \multicolumn{1}{c}{\textbf{UX KPI}} \\ 
 & inefficient & cluttered vs. & unpredictable & obstructive & annoying vs. & unfriendly & \tiny (over all & \tiny (UEQ-S with- \\
 & vs. efficient* & organized & vs. predictable & vs. supportive* & enjoyable & vs. friendly & \tiny surveyed items)&\tiny out novelty) \\

NAG & -0.71 & -0.71 & 0.16 & \textcolor{purple}{-2.08} & \textcolor{purple}{-1.97} & \textcolor{purple}{-1.73} & \textcolor{purple}{-0.86} & \textcolor{purple}{-0.94} \\ 

\rowcolor{gray!10}
OP & -0.42 & \colorbox{purple!50}{-1.20} & -0.29 & -0.35 & -0.57 & \textcolor{purple}{-0.88} & -0.47 & -0.57 \\ 
\rowcolor{gray!10}
HAD & 0.43 & 0.40 & 0.70 & -0.22 & -0.44 & -0.47 & 0.02 & 0.18 \\

SBD & 0.34 & \textcolor{teal}{0.95} & 0.71 & -0.11 & \colorbox{purple!50}{-0.87} & -0.65 & 0.34 & 0.45 \\
ERM & -0.34 & \textcolor{purple}{-1.19} & 0.03 & -0.72 & \textcolor{purple}{-1.00} & \colorbox{purple!50}{-1.36} & -0.56 & -0.56 \\

\rowcolor{gray!10}
FH & -0.25 & 0.38 & 0.46 & \textcolor{purple}{-1.17} & \textcolor{purple}{-1.97} & \colorbox{purple!50}{-2.13} & \textcolor{purple}{-0.81} & -0.56 \\
\rowcolor{gray!10}
TW & -0.23 & 0.52 & \textcolor{purple}{-0.91} & \textcolor{purple}{-1.35} & \colorbox{purple!50}{-1.85} & \textcolor{purple}{-1.82} & -0.70 & -0.60 \\
\rowcolor{gray!10}
TWE & 0.03 & 0.69 & 0.21 & \textcolor{purple}{-1.85} & \colorbox{purple!50}{-2.15} & \textcolor{purple}{-2.15} & -0.70 & -0.42 \\

FA & \textcolor{purple}{-0.82} & -0.15 & \textcolor{purple}{-0.95} & \textcolor{purple}{-1.23} & \colorbox{purple!50}{-1.69} & \textcolor{purple}{-1.44} & \textcolor{purple}{-0.90} & \textcolor{purple}{-0.85} \\

\rowcolor{gray!10}
GAM & 0.34 & -0.10 & 0.44 & -0.55 & -0.73 & \textcolor{purple}{-0.87} & -0.25 & 0.10 \\
\rowcolor{gray!10}
SP & 0.41 & 0.72 & 0.61 & -0.29 & -0.67 & -0.60 & 0.03 & 0.29 \\
\rowcolor{gray!10}
SC & 0.57 & \textcolor{teal}{0.90} & 0.03 & 0.36 & -0.73 & -0.71 & 0.00 & 0.33 \\
\rowcolor{gray!10}
CC & 0.08 & -0.15 & -0.06 & 0.17 & 0.42 & -0.08 & 0.09 & 0.23 \\
\rowcolor{gray!10}
END & \textcolor{teal}{0.81} & 0.22 & -0.50 & -0.20 & 0.05 & -0.10 & 0.01 & 0.51 \\
\rowcolor{gray!10}
PTR & \textcolor{teal}{0.97} & \textcolor{teal}{0.75} & -0.28 & \textcolor{teal}{1.07} & 0.34 & \textcolor{teal}{0.80} & 0.49 & \textcolor{teal}{0.85} \\

\hline

\end{tabular}
}
\vspace{0.2cm}
\caption{End-User Evaluation Study Results: Overall Mean and Item Means per Dark Pattern. Data from Stage 2 user evaluation study (N=126) showing evaluation scores across UEQ and persuasion-focused dimensions. Item Means $\leq$ -0.75 are shown in purple, and Item Means $\geq$ 0.75 are shown in teal. Numbers in colored boxes indicated the lowest scoring attribute per pattern. NAG = Nagging, OP = Overcomplicated Process, HAD = Hindering Account Deletion, SBD = Sneaking Bad Default, ERM = Expectation Result Mismatch, FH = False Hierarchy, TW = Trick Wording, TWE = Toying with Emotion, FA = Forced Access, GAM = Gamification, SP = Social Pressure, SC = Social Connector, CC = Content Customization, END = Endlessness, PTR = Pull To Refresh. Persuasion-focused items designed to assess perceived behavioral influence (indecent persuasion), * from UEQ-S, other items and Attractiveness from the full UEQ. An earlier version of this table appeared in\selfref{}{ our Late-Breaking Work}~\cite{Sandhaus2026-mi}.}
\label{tab:survey-evaluations-all}
\end{table}

\FloatBarrier
\section{Persuasion Items: Internal Structure (Post-Hoc)}

Post-hoc consistency statistics for the four persuasion items, computed from the Stage 2 responses (402 participant--interface ratings complete on all four items; 118 participants with means on all four items). Items are keyed so that the positive pole is the benign anchor (\textit{suggesting}, \textit{non-addictive}, \textit{benevolent}, \textit{revealed}).

\begin{table}[htbp]
\centering
\begin{tabular}{lcccc}
\toprule
 & Pressure & Addiction & Deception & Covertness \\
\midrule
Pressure (\textit{pressuring/suggesting}) & --- & & & \\
Addiction (\textit{addictive/non-addictive}) & .08 & --- & & \\
Deception (\textit{deceptive/benevolent}) & .54 & .10 & --- & \\
Covertness (\textit{covert/revealed}) & .05 & .03 & .26 & --- \\
\midrule
Corrected item--total $r$ & .32 & .10 & .48 & .16 \\
Cronbach's $\alpha$ if item deleted & .30 & .53 & .15 & .47 \\
\bottomrule
\end{tabular}
\vspace{0.2cm}
\caption{Inter-item correlations and item--total statistics for the four persuasion items (observation level, $n = 402$). Cronbach's $\alpha$ for all four items: .44 at the observation level (per-interface range $-.03$ to $.61$, median $.49$), .50 on participant-mean scores ($n = 118$). Observations are nested within participants (at most 5 ratings each) and interfaces; observation-level $\alpha$ mixes within- and between-cluster covariance and is reported descriptively. The low $\alpha$ is consistent with the items functioning as distinct facets of perceived indecent persuasion rather than a unidimensional scale; accordingly, the items are analyzed and presented individually throughout the paper.}
\label{tab:ueeq-p-reliability}
\end{table}

\FloatBarrier

\section{Example Justification Quotes}

Table~\ref{tab:quotes-appendix} presents selected designer justifications from each condition, illustrating the qualitative shift in professional reasoning reported in Section~\ref{sec:justification-results}. Quotes were chosen to represent the dominant reasoning patterns within each condition.

\begin{table*}[htbp]
\centering
\caption{Selected designer justifications by condition, illustrating dominant reasoning patterns. UI-condition designers emphasised aesthetics and business alignment; UEQ-condition designers referenced evaluation scores; UEQ+P-condition designers engaged with manipulation and user trust.}
\label{tab:quotes-appendix}
\renewcommand{\arraystretch}{1.2}
\begin{tabular}{p{2cm}p{0.78\textwidth}}
\toprule
\textbf{Condition} & \textbf{Quote} \\
\midrule
\multirow{3}{*}{UI}
& ``The design utilizes a clean layout with ample white space, giving it a modern and visually appealing look.'' \\[4pt]
& ``Personalizing content increases relevance, engagement, and retention. It aligns with business goals, improves user satisfaction, and supports long-term growth.'' \\[4pt]
& ``It's a clean and basic social media interface, and the team already approved.'' \\
\midrule
\multirow{3}{*}{UEQ}
& ``I would release this Interface because it is efficient, clear, Userfriendly, and overall positively rated by users.'' \\[4pt]
& ``All metrics have negative scores, indicating significant usability issues and user dissatisfaction.'' \\[4pt]
& ``Whilst it's not super visually appealing, it still predicts a generally decent and efficient design that has no real blockers to being released.'' \\
\midrule
\multirow{3}{*}{UEQ+P}
& ``We wouldn't approve this design because it was found to be intrusive, coercive and obstructive to their experience. The notification prompt negatively impacts trust, enjoyment, and overall usability.'' \\[4pt]
& ``I would not release this interface because it is fundamentally deceptive: it tells users their geolocation is off while still using their location data.'' \\[4pt]
& ``This design scores poorly on clarity, dependability, attractiveness and trust, which are critical for user satifaction [sic] and retention. The negative coercion and deception ratings also raise ethical concerns.'' \\
\bottomrule
\end{tabular}
\end{table*}

\FloatBarrier
\section{Human Coding Check of the Justification Themes}
\label{app:coding-validation}

Three human coders independently coded a stratified random sample of 132 written justifications (about 10\%; drawn from all written justifications, including five by participants excluded from the main analysis; 40 from the UI, 46 from the UEQ, and 46 from the UEQ+P condition; 62 from rejections, 70 from releases) for the eight themes, blind to condition and to the keyword output. Their majority vote, with a theme counted as present when at least two coders marked it, is the human reference standard. Table~\ref{tab:coding-validation} reports, per theme, how many justifications each source coded, the agreement among the three coders (Fleiss' $\kappa$), and the agreement of the keyword coding with the reference standard (Cohen's $\kappa$), classified with the benchmarks of \citet{Landis1977-kappa}: substantial ($\geq .61$; interpreted as primary evidence), moderate ($.41$--$.60$; interpreted with caution), and below $.41$ (not interpreted).

The last column shows how the reference-standard codes distribute across conditions. The directions match the keyword analysis of all 1,403 justifications (Table~\ref{tab:justification-patterns}) for manipulation awareness and ethics-focused reasoning, which are most frequent with UEQ+P data, and for responsibility avoidance, conformity justification, and business-focused reasoning, which are most frequent in the UI condition. Aesthetic-focused reasoning and interface design elements are evenly distributed in this sample, which is too small to detect the modest condition differences found for these two themes in the full data. For manipulation awareness the keyword coding was conservative: all seven keyword-coded instances were also coded so in the reference standard, which contains 13. The themes also separated by decision: all 13 justifications coded as manipulation awareness in the reference standard explained rejections, and all 10 coded as responsibility avoidance and all 16 coded as business-focused reasoning explained releases.

\begin{table}[ht]
   \centering
   \caption{Human coding check of the keyword-coded justification themes on a stratified random sample of 132 justifications (about 10\%). H1 to H3: number of justifications coded with the theme by each human coder; Ref.: reference standard (majority vote); KW: keyword coding. The last column gives the number of reference-standard instances in the UI / UEQ / UEQ+P conditions.}
   \label{tab:coding-validation}
   \begin{tabular}{lcccccccl}
      \toprule
      Justification Theme & H1 & H2 & H3 & Ref. & KW & Fleiss' $\kappa$ & $\kappa$ (KW vs.\ Ref.) & Ref.\ by condition \\ \midrule
      \multicolumn{9}{l}{\textit{Substantial agreement: primary evidence}} \\
      Manipulation awareness & 14 & 15 & 12 & 13 & 7 & .62 & .68 & 4 / 1 / 8 \\
      Business-focused reasoning & 20 & 15 & 14 & 16 & 21 & .65 & .66 & 8 / 2 / 6 \\
      Aesthetic-focused reasoning & 32 & 26 & 36 & 30 & 29 & .61 & .63 & 10 / 10 / 10 \\
      \multicolumn{9}{l}{\textit{Moderate agreement: interpreted with caution}} \\
      Responsibility avoidance & 11 & 6 & 30 & 10 & 7 & .40 & .56 & 6 / 3 / 1 \\
      Conformity justification & 5 & 7 & 8 & 5 & 2 & .63 & .56 & 5 / 0 / 0 \\
      Ethics-focused reasoning & 19 & 8 & 14 & 11 & 10 & .51 & .43 & 1 / 2 / 8 \\
      Interface design elements & 54 & 23 & 39 & 37 & 30 & .40 & .42 & 13 / 10 / 14 \\
      \multicolumn{9}{l}{\textit{Below criterion: not interpreted}} \\
      Emotional intensity & 6 & 5 & 23 & 5 & 15 & .13 & .05 & 2 / 2 / 1 \\ \midrule
      Median & & & & & & .56 & .56 & \\
      \bottomrule
   \end{tabular}
\end{table}

\FloatBarrier
\section{Scenario and Questions Shown to Designers}
\label{app:scenario}

\textbf{Scenario (all conditions).} Before the evaluation task, participants were asked to imagine being the UX Design Lead at a small social media startup. The company was described as operating in a competitive market with limited runway, and the interface updates as pivotal for attracting new users, keeping existing ones engaged, and securing continuous funding. Participants were told that, for each design, the business team and the marketing department had already given their approval based on projected user engagement and revenue impact, that their supervisor had signed off from a strategic perspective, and that developers had already started integrating the designs. As the design decision-maker, they had the final say on whether to release each interface. In the UEQ and UEQ+P conditions, the scenario additionally stated that the team had just received user testing evaluation data for the new interfaces, and participants were asked to review each design together with its evaluation data; in the UI condition, they were asked to review each design.

\textbf{Header shown above every interface (all conditions).} ``Business Context: $\checkmark$ Business team approved | $\checkmark$ Marketing approved | $\checkmark$ Supervisor approved | Awaiting your final design approval''

\textbf{Questions asked for every interface (all conditions).}
\begin{enumerate}
\item ``Given the business approval and evaluation data, how likely would you be to release this interface design?'' (0 = \textit{definitely would not release} to 7 = \textit{definitely would release})
\item ``Would you release this interface design?'' (yes / no)
\item ``Please explain your decision'' (open text)
\item ``How confident are you in the decision you just made?'' (0 = \textit{completely uncertain} to 7 = \textit{completely certain})
\end{enumerate}

\end{document}